\documentclass[twocolumn,epjc3]{svjour3}  
\smartqed
\RequirePackage{graphicx}
\RequirePackage{fix-cm}
\usepackage{amsmath}
\usepackage{amssymb}
\usepackage{bbold}
\usepackage{bm}
\usepackage{color,graphicx}
\usepackage{slashed}
\usepackage{comment}
\usepackage{cite}
\usepackage{hyperref}
\usepackage{subcaption}
\usepackage{makecell}
\usepackage[dvipsnames]{xcolor}
\usepackage{pifont}
\usepackage{caption}
\usepackage{float}
\usepackage{algpseudocode}
\usepackage{algorithm}
\usepackage{longtable}
\usepackage{multirow}
\usepackage{xspace}
\usepackage{microtype}
\usepackage{subcaption}
\usepackage[most]{tcolorbox}
\usepackage{fontawesome5}   

\newtcolorbox[auto counter]{promptbox}[2][]{
    enhanced,
    breakable,
    colback=gray!5,
    colframe=black!60,
    boxrule=0.5pt,
    arc=1mm,
    fonttitle=\bfseries,
    title={Prompt~\thetcbcounter: #2},
    #1
}

\DeclareMathSymbol{\mathbbE}{\mathord}{AMSb}{"45}

\DeclareMathSymbol{\mathbbH}{\mathord}{AMSb}{"48}
\DeclareMathSymbol{\mathbbR}{\mathord}{AMSb}{"52}

\newcommand{\MG}{\texttt{MadGraph5}\xspace}
\newcommand{\smeft}{\texttt{SMEFTsim}\xspace}

\usepackage{array}
    \newcolumntype{P}[1]{>{\centering\arraybackslash}p{#1}}
    \newcolumntype{M}[1]{>{\centering\arraybackslash}m{#1}}

\journalname{Eur. Phys. J. C}
\begin{document}

\renewcommand\labelitemi{$\vcenter{\hbox{\tiny$\bullet$}}$}

\title{\texttt{PRAXIS}: PRocess-Aware eXploration In SMEFT
}

\author{Brandon Kriesten\thanksref{e1,addr1}
        \and
        T.~J.~Hobbs\thanksref{e2,addr1} 
}

\thankstext{e1}{bkriesten@anl.gov}
\thankstext{e2}{tim@anl.gov}

\institute{High Energy Physics Division, Argonne National Laboratory, Lemont, IL 60439 \label{addr1}
}

\date{Received: date / Accepted: date}

\maketitle

\begin{abstract}

Effective field theory (EFT)-based approaches to constrain physics beyond the Standard Model (BSM) have been adopted widely in recent years. Among such EFT approaches, the phenomenological deployment of the Standard Model EFT (SMEFT) has been complicated by the large number of operators and the challenging question of which SMEFT-mediated interactions a given measurement is actually able to probe.
{\sloppy
We confront this question by direct calculation, introducing \texttt{PRAXIS}, a process-aware framework which steers \texttt{MadGraph5\_aMC@NLO} and \texttt{SMEFTsim} to determine, coefficient-by-coefficient, whether a dimension-6 operator interferes with the SM at $\mathcal{O}(\Lambda^{-2})$ for a specified process and consistent set of theory assumptions.
We illustrate our approach in a phenomenological study, applying \texttt{PRAXIS} to twelve hadronic processes and to $e^+e^- \to \mu^+\mu^-$ over the 60 CP-even Warsaw-basis coefficients of the $U(3)^5$-symmetric SMEFT; we find that the operator basis separates into those which interfere in the massless limit, those admitted only through fermion-mass and Yukawa effects, and those absent at this order; \textit{e.g.}, the reachable set for neutral-current Drell-Yan grows from 17 to 31 operators once masses are restored.
We further show that the hierarchy among reachable operators is a property of the observable rather than of the operator, and that the computed responses satisfy exact relations fixed by the electroweak input scheme.
Finally, we illustrate the use of \texttt{PRAXIS} as a preprocessing layer for likelihood analyses of the kind arising in agentic workflows, and compare against a frontier language model.
\par}

\vspace{0.15cm}

\noindent ANL-HEP-192025 \\
\href{https://github.com/ML4HEP-Theory/PRAXIS}{\faGithub\ \texttt{ML4HEP-Theory/PRAXIS}}

\end{abstract}

\section{Introduction}
\label{sec:intro}

A substantial share of the program at the upcoming HL-LHC is motivated by the search for new fundamental physics beyond the Standard Model (BSM). A dominant assumption in these searches is the well-motivated notion that the BSM is massive beyond the electroweak scale, $\Lambda \gg M_W$, such that it becomes possible to treat the SM itself as an effective field theory (EFT) of these underlying dynamics; SMEFT operationalizes this physical picture into a systematic expansion in the New Physics scale, $\Lambda$, organized according to operator dimension. An advantage of the SMEFT framework is its comparative minimalism relative to BSM model building based on specific UV-complete scenarios which may enfold a diverse array of internal degrees-of-freedom or other dynamical assumptions. While such scenarios can be theoretically attractive given, {\it e.g.}, their renormalizability, they ultimately fully stipulate the field content and pattern of couplings and interactions in a way which is `top-down' with the potential to bias New Physics searches based on a narrow subset of allowable theories.

{\sloppy The Standard Model effective field theory (SMEFT)~\cite{smeftreview,warsaw} provides a systematically extensible and more model-agnostic framework for capturing the effects of heavy New Physics in collider observables at energy scales well below the New Physics scale, $\Lambda$.
As one of the more widely-adopted `bottom-up' EFT approaches, it can be truncated at an arbitrary mass-dimension, with the full basis of operators specified completely at the chosen truncation. The philosophy of SMEFT in this case is that a wide array of massive New-Physics theories can be parametrized in this manner, with corresponding projections of specific UV models onto the SMEFT basis being possible. At the same time, a guiding notion of SMEFT is the potential to carry out global fits to a wide array of high-energy data, with the degrees-of-freedom of such a global fit being the Wilson coefficients of the chosen SMEFT operators. The dream of the SMEFT analyzer in this context would be a practical workflow in which massive New Physics theories produce characteristic patterns of deviations, $C_i \neq 0$, in the Wilson coefficients which would then ideally match to concrete UV-complete models to indicate the underlying dynamics.
\par}

Progress in SMEFT global analyses~\cite{fitmaker,smefit} has enabled simultaneous fits across electroweak precision observables, Higgs measurements, top-quark and dijet measurements, and high-mass Drell-Yan data, highlighting the importance of process complementarity in constraining physics beyond the Standard Model and in extending precision studies beyond $\mathcal{O}(\Lambda^{-2})$.
At the same time, however, only a subset --- often a comparatively small fraction --- of available operators are admitted for active fitting, partly owing to the relative sparsity of hadronic data from the LHC to constrain the full landscape of possible SMEFT-mediated interactions. In fact, a persistent bottleneck in constraining the SMEFT parameter space, even at dim-6, has been the challenge of identifying the most relevant operators to activate given a set of prospective data.

In practical phenomenological analyses, a triage problem therefore emerges: for a given collider (sub)process, care is needed in consistently identifying which operators contribute at a specified operator dimension. At $\mathcal{O}(\Lambda^{-2})$, dimension-6 contributions enter via interference between Standard Model amplitudes and amplitudes with a single dimension-6 operator insertion. This interference often dominates the BSM sensitivity within the EFT validity region.
If this interference vanishes, the leading effects are promoted to $\mathcal{O}(\Lambda^{-4})$, either through squared dimension-6 terms, double insertions of dimension-6 operators, or through interference between the Standard Model and dimension-8 operators. It is therefore important to identify, for a given collider process, not only which operators are reachable at a specified truncation order, but also whether their contributions are genuinely forbidden or merely mass- or Yukawa-suppressed. In this work, we focus on CP-even dimension-6 operators in the Warsaw basis at leading order and define \textbf{operator reachability} for a given collider process as the existence of a non-vanishing interference contribution at $\mathcal{O}(\Lambda^{-2})$. More broadly, we introduce \texttt{PRAXIS} as a process-aware automated framework for operator triage in SMEFT under a specified truncation order and set of theory assumptions.
As a theoretical entry to navigate this curse of dimensionality problem, we have developed \texttt{PRAXIS}; this tool allows the rapid exploration of the SMEFT parameter space.
In its present implementation, we apply \texttt{PRAXIS} to the $\mathcal{O}(\Lambda^{-2})$ reachability problem, providing a practical starting point for SMEFT phenomenology and future autonomous global-fitting workflows.

To formalize this reachability criterion, we begin from the SMEFT effective Lagrangian constructed from higher-dimensional ($d>4$) operators, $\mathcal{Q}_{i}^{(d)}$, alongside corresponding Wilson coefficients, $C_{i}^{(d)}$,
\begin{eqnarray}
    \mathcal{L}_{\mathrm{SMEFT}} = \mathcal{L}_{\mathrm{SM}} +\sum_{d=6, 8, \dots}\sum_{i}\frac{C_{i}^{(d)}}{\Lambda^{d-4}}\mathcal{Q}_{i}^{(d)}\,.
\end{eqnarray}
For a given collider hard-scattering process\footnote{In this work, we concentrate on processes which are observable in high-energy interactions typified by the LHC and therefore bypass odd-power corrections such as $\sim1/\Lambda, 1/\Lambda^3$, which enter at dimension-5 and -7, respectively, and are relevant for $\mathrm{B}\!-\!\mathrm{L}$-violating effects outside the scope of this analysis.}, standard power counting thus admits an expansion of the underlying amplitude within SMEFT in powers of $1/\Lambda^2$,
\begin{eqnarray}
    \mathcal{M} &=& \mathcal{M}_{\mathrm{SM}}
    + \frac{1}{\Lambda^{2}}\,\mathcal{M}^{(6)}
    + \frac{1}{\Lambda^{4}}\Big(\mathcal{M}^{(6,6)} + \mathcal{M}^{(8)}\Big) \nonumber \\
    && \ \ \ \ \ \ \ +\ \mathcal{O}(\Lambda^{-6})\,,
\end{eqnarray}
in which each of the constituent amplitudes are
\begin{eqnarray} &&\mathcal{M}^{(6)} = \sum_{i} C^{(6)}_{i}\,\mathcal{M}^{(6)}_{i}\,, \nonumber \\
                 &&\mathcal{M}^{(6,6)} = \sum_{i,j} C^{(6)}_{i}C^{(6)}_{j}\,\mathcal{M}^{(6,6)}_{ij}\,, \nonumber \\
                 &&\mathcal{M}^{(8)} = \sum_{i} C^{(8)}_{i}\,\mathcal{M}^{(8)}_{i}\,. \end{eqnarray}
As such, the full squared amplitude up to $\mathcal{O}(1/\Lambda^4)$ may be written as
\begin{eqnarray}
    \overline{|\mathcal{M}|^{2}} &=& \overline{|\mathcal{M}_{\mathrm{SM}}|^{2}}
    + \frac{2}{\Lambda^{2}}\,\Re e\,\overline{\mathcal{M}_{\mathrm{SM}}^{*}\mathcal{M}^{(6)}} \nonumber \\
    && +\ \frac{1}{\Lambda^{4}}\Bigg[\overline{|\mathcal{M}^{(6)}|^{2}}
    + 2\,\Re e\,\overline{\mathcal{M}_{\mathrm{SM}}^{*}
      \big(\mathcal{M}^{(6,6)} + \mathcal{M}^{(8)}\big)}\Bigg] \nonumber \\
    && +\  \mathcal{O}(\Lambda^{-6})\,.
\end{eqnarray}
At $\mathcal{O}(\Lambda^{-2})$, the cross section is linear in the CP-even Wilson coefficients $\sigma = \sigma_{\rm SM} + \frac{1}{\Lambda^{2}}\sigma^{(6)} + \mathcal{O}(\Lambda^{-4})$ where,
\begin{eqnarray}
    \sigma^{(6)}\left(\left\{ C_{j}^{(6)}\right\} \right) = \sum_{i}C_{i}^{(6)}\sigma_{i}^{(6)}\, ,
\end{eqnarray}
and with $\sigma_{i}^{(6)} \propto 2\Re e\left(\mathcal{M}_{\rm SM}^{*}\mathcal{M}_{i}^{(6)} \right)$ we can then define the change in the interference contribution due to the presence of a specific amplitude as,
\begin{eqnarray}
    \Delta\sigma_{i} = \frac{C_{i}^{(6)}}{\Lambda^{2}}\sigma_{i}^{(6)}.
\end{eqnarray}
 This motivates a practical definition of operator reachability: for a specified collider process, an operator is reachable at $\mathcal{O}(\Lambda^{-2})$ if
\begin{eqnarray}
    \frac{\partial \sigma}{\partial C_{i}^{(6)}}  \neq 0\, .
\label{eq:decision}
\end{eqnarray}
Operationally, this condition is implemented by turning on one Wilson coefficient at a time, setting all others to zero, and evaluating the interference-only contribution to the partonic cross section.

In the present implementation, \texttt{PRAXIS} drives an implementation of \MG~\cite{mg5} with a \smeft~\cite{smeftsim1,smeftsim3} UFO~\cite{ufo} file at leading order assuming an approximate $U(3)^{5}$ universal flavor symmetry. The orchestrator algorithm scans over individual Wilson coefficients and records, for a user-specified process and set of theory assumptions, the subset of Warsaw-basis operators that satisfy the reachability criterion at $\mathcal{O}(\Lambda^{-2})$. The current release targets CP-even operators and stores the resulting map in a lightweight \texttt{Python} dictionary for downstream phenomenological analyses.

As modern phenomenological analyses enter the precision domain and AI/ML workflows mature, it is increasingly important to automate the data generation process within effective field theory analysis with all operators switched on. For instance, a foundation model trained across collider processes with SMEFT insertions should encounter as many operators as possible to build a robust and complete representation of SMEFT as a theory. For example, in neutral-current Drell-Yan, dimension-6 dipole operators such as $\mathcal{Q}_{eW}$ can be suppressed by fermion masses, and yet are crucial for completeness of the internal representation. In particular, this strategy prevents the scientific representation layer as relevant for a foundation model from conflating small with forbidden contributions; this construction allows \texttt{PRAXIS} to curate data even for rare operator patterns as required for capturing aspects of the underlying SMEFT formalism. In our current implementation of \texttt{PRAXIS}, the user can control whether fermion masses are nonzero and thereby isolate those dimension-6 operators which may be mass-suppressed in particular collider settings.

We point out that \texttt{PRAXIS} appears within a broader landscape of agentic tools, methods, and frameworks for particle phenomenology which has undergone a dramatic growth in the past $\sim$year. Recent works span physics workflow orchestration, analysis, detector and software design, theory construction, and benchmarking and validation. Frameworks like ArgoLOOM, HEPTAPOD, PhysMaster, and related studies explore how agents can coordinate scientific software, literature, and computational tools across extended research tasks \cite{Bakshi:2025fgx,Menzo:2025cim,Miao:2025sms,Fox:2026dqc} as well as frontiers. In experimental analyses, agents have also been used to generate code, operate ROOT-based environments, reproduce measurements, analyze LEP and BESIII data, and interpret BSM searches~\cite{Diefenbacher:2025zzn,Gendreau-Distler:2025fsj,Badea:2026klb,Moreno:2026mqk,He:2026jjb,Desai:2026nmx,Cakir:2026jev}. Experimental design and software-oriented systems include agentic detector optimization, experiment simulation, event-generation workflows, and end-to-end collider-analysis architectures \cite{Hill:2026naa,Chung:2026elz,Plehn:2026gxv,Qiu:2026iby}. Theory-focused applications range from symbolic regression and lattice-QCD extraction to autonomous hypothesis generation, diagrammatic calculation, electroweak phase-transition studies, and SMEFT phenomenology \cite{Song:2025odk,Tan:2026ier,Agrawal:2026lvg,Menzo:2026qrl,Wang:2026jjn,Guo:2026ifi}.
Complementary benchmarking and reproducibility studies evaluate agent performance, critic-actor reasoning, and the ability to reproduce published particle-physics analyses~\cite{Atif:2026eju,Birk:2026zpd,Niarchos:2026fbt,Faroughy:2026dkj}. These studies (representing a limited sampling) underscore the extremely rapid recent progression from agents for isolated coding or information-retrieval assistance toward more integrated systems capable of planning, executing, validating, and interpreting substantial components of the HEP research pipeline.

The remainder of this article is organized as follows. In Sec.~\ref{sec:praxis} we describe the \texttt{PRAXIS} conventions and setup (Sec.~\ref{sec:conventions}), the implementation of the decision rule (Sec.~\ref{sec:implementation}), and a set of analytic validations (Sec.~\ref{sec:analytic}). Results are presented in Sec.~\ref{sec:results}: following an overview of the hadronic reachability maps, we examine neutral-current Drell-Yan (Sec.~\ref{sec:examples}) and Higgs-strahlung (Sec.~\ref{sec:zh}) in detail, extend the analysis to lepton-collider observables and their connection to electroweak precision likelihoods (Sec.~\ref{sec:leptons}), and compare against a frontier language model (Sec.~\ref{sec:llm}). We conclude with future directions in Sec.~\ref{sec:conclusion}, and collect the operator mappings for all processes in~\ref{sec:appA}.

\section{\texttt{PRAXIS}: exploring SMEFT operators in collider processes}
\label{sec:praxis}

The goal of \texttt{PRAXIS} is to define a process-dependent set of dimension-6 Warsaw basis SMEFT Wilson coefficients determined to yield a non-vanishing contribution to the partonic hard-scatter of a user-defined collider process at an order of the New Physics scale, $\mathcal{O}(\Lambda^{-2})$. For a fixed set of collider inputs (center of mass energy, kinematic phase space cuts, hadronic structure inputs/PDFs, SM parameters) and theory assumptions (CP restrictions, flavor symmetries, operator basis, fermion-mass and Yukawa settings), \texttt{PRAXIS} returns a lightweight \texttt{Python} dictionary suitable for downstream workflows such as agentic pipelines. Operationally, \texttt{PRAXIS} acts as an orchestration layer around \MG steering a \smeft UFO model. It iterates over a predefined list of SMEFT Wilson coefficients, toggles one coefficient at a time, calculates the SM-SMEFT interference contribution to the scattering matrix element, and declares an operator ``reachable" when \MG returns a non-vanishing interference contribution.

\subsection{Conventions and Setup}
\label{sec:conventions}

\textbf{SMEFT basis, CP-restrictions, flavor symmetries.} Throughout, we will work in the dimension-6 SMEFT Warsaw basis~\cite{warsaw} restricted to CP-even, real-valued Wilson coefficients. We impose an approximate $\mathrm{U}(3)^5$ symmetry which in total reduces the number of independent Wilson coefficients from 2499~\cite{rge3} in the full flavor basis to 60. The resulting set of 60 Wilson coefficients defines the full scan space over which \texttt{PRAXIS} will iterate. We note that the assumption of CP conservation and the $\mathrm{U}(3)^5$ symmetry can be relaxed in future work.

\noindent{\textbf{Collider and SM inputs.}} We fix the PDF conventions to those standard with \MG simulations of leading order collider processes: the partonic species initiated in the colliding protons exclude the heavy flavors (top/bottom); the input PDF fixes the strong coupling, $\alpha_{s}$, and the QCD evolution; and finally, the SM electroweak parameters and couplings are kept at the default values of the model's parameter card. All calculations are carried out with \texttt{MadGraph5\_aMC@NLO} v3.5.9~\cite{mg5} and the \smeft 3.0.2 model \texttt{SMEFTsim\_U35\_MwScheme\_UFO}~\cite{smeftsim1,smeftsim3}, \textit{i.e.}, in the $\{M_W, M_Z, G_F\}$ electroweak input scheme. 
{\sloppy By construction, the hadronic survey leaves the \MG run card at its defaults: the parton distributions (NNPDF2.3 LO, \texttt{nn23lo1} \cite{Ball:2012cx}), the beam energies, the dynamical scale choice, and the generation-level cuts are those shipped with v3.5.9, with $10^4$ events per run. This practice is driven by the fact that reachability is primarily a property of the amplitude rather than of the collider configuration, which generally governs the magnitudes of the responses through the phase-space integration; a common default setup keeps the survey uniform across processes and reproducible without process-by-process tuning. The one exception is the $e^+e^-$ study of Sec.~\ref{sec:leptons}, in which the beam energies and polarizations are set explicitly.
\par}
We note that this model includes the SM loop-induced $hgg$, $h\gamma\gamma$, and $hZ\gamma$ couplings as effective vertices; reachability is therefore evaluated at leading order in the model as implemented, such that channels proceeding through $gg \to h^{(*)}$ are retained.

\noindent{\textbf{Fermion masses and Yukawa couplings.}} A key notion in operator reachability at $\mathcal{O}(\Lambda^{-2})$ is whether chirality flipping structures (notably dipole and Yukawa-like operators) are treated as vanishing in the light-fermion massless limit. \texttt{PRAXIS} practically exposes these operators by implementing a binary switch which allows the user to toggle the masses and Yukawa couplings of $u$, $d$, $s$, $c$, $e$, and
$\mu$, together with the $\tau$ Yukawa coupling, leaving the
third-generation quarks massive. This allows the user to identify directly mass and Yukawa suppressed contributions to the specific Lagrangian.

\noindent{\textbf{Normalization.}} In the remainder of this work, we restrict our discussion to dimension-6 operators and suppress the explicit operator-dimension superscript, such that $C_{i} = C_{i}^{(6)}$ and $\mathcal{Q}_{i} = \mathcal{Q}_{i}^{(6)}$. In its scans, \texttt{PRAXIS} assigns a reference value to one Wilson coefficient $C_{i} = 1$ (user defined) and sets all other Wilson coefficients $C_{j \neq i} = 0$. Since the interference contribution is linear in choice of $C_{i}$, the returned integrated cross section scales with choice of the Wilson coefficient. The reachability decision is only dictated if the cross section multiplied by the Wilson coefficient is identically $0$ for the user-specified process and underlying assumptions.

\begin{figure*}
    \centering

    \includegraphics[width=\linewidth]
        {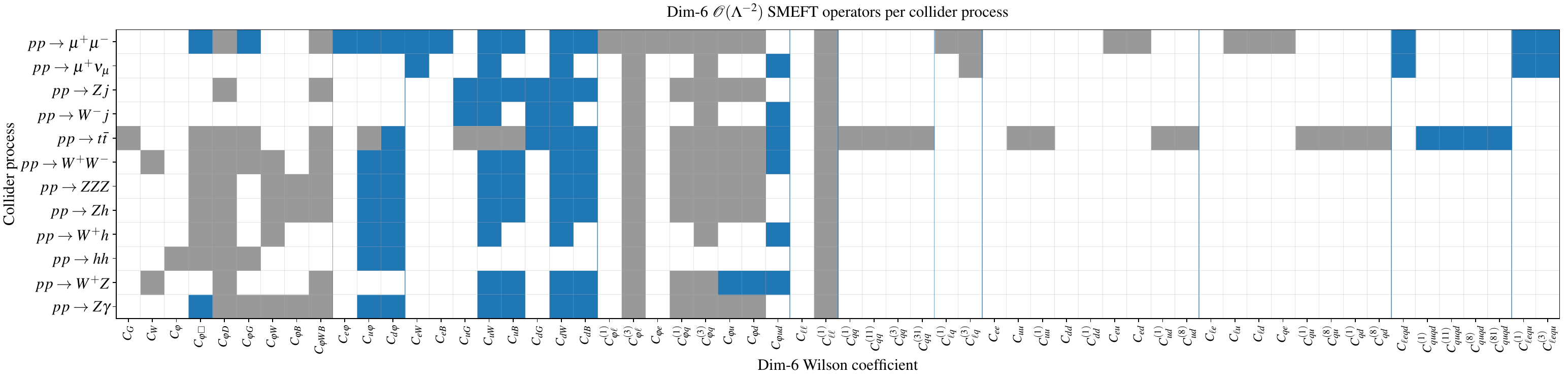}

    \makebox[\linewidth][l]{%
        \includegraphics[width=0.25\linewidth]
            {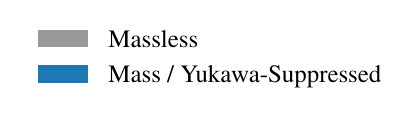}%
    }
    \caption{Process-dependent reachability of dimension-6 SMEFT operators at $\mathcal{O}(\Lambda^{-2})$ for twelve proton-proton collision processes, as determined by \texttt{PRAXIS}. The horizontal axis lists the 60 Warsaw-basis Wilson coefficients under the assumed $U(3)^5$ flavor symmetry, while the vertical axis identifies the corresponding collider processes. Shaded cells indicate operators that contribute through interference with the Standard Model amplitude, distinguishing those that contribute in the massless-fermion limit (in gray) from additional operators whose contributions require nonzero fermion masses and Yukawa couplings (in blue). Unshaded cells indicate operators for which no contribution is generated. Entries proceeding through $gg \to h^{(*)}$ --- \textit{e.g.}, $C_{\varphi G}$ for $pp \to \mu^+\mu^-$ --- arise via the effective SM Higgs couplings of the \smeft model; in particular, the $pp \to hh$ row proceeds entirely through the effective $hgg$ vertex and should be regarded as illustrative.}
    \label{fig:wcmap}
\end{figure*}

\subsection{Implementation of Decision Rule}
\label{sec:implementation}

\texttt{PRAXIS} implements the decision rule of Eq.~(\ref{eq:decision}) by orchestrating a sequence of \MG runs while toggling a single Wilson coefficient at a time and calculating the interference-only contribution to the cross section. The implementation is intentionally minimal: a temporary \MG process directory is written, the parameter cards are modified with the input theory assumptions and Wilson coefficient activation, the Monte Carlo integration is launched within the temporary directory and looped over the full initial set of Wilson coefficients, the temporary directory is parsed searching for non-zero cross section values, and the resulting coefficients are collected and written to a python dictionary keyed by the \MG process string.   

\begin{enumerate}
    \item \textbf{Initialize:} validate user-defined paths to \MG location, create a temporary working directory, and load the internal list of Wilson coefficients to be tested under the chosen flavor/CP assumptions dictated by the chosen UFO file, in this case \smeft.
    \item \textbf{Generate process:} write a \MG process script that imports the \smeft UFO model, defines the specific collider process of interest, and builds an output directory for integration.
    \item \textbf{Loop over coefficients:} for each $C_i$ in the scan list,
    \begin{enumerate}
        \item set $C_i$ to the user-defined quantity and all $C_{j\neq i}=0$ in the parameter card (and set the fermion-mass/Yukawa option dictated by the binary input);
        \item launch \MG to compute the interference-only cross section for the specified collider process;
        \item parse $\Delta \sigma_i$ from the \MG results file(s);
        \item if the result is non-zero and a directory for that run is created, add $C_i$ to the reachable set $\mathcal{R}$.
    \end{enumerate}
    \item \textbf{Finalize:} write the \texttt{Python} dictionary to disk and clean up temporary directory and process runs.
\end{enumerate}

The total runtime scales linearly with the number of tested coefficients, with the dominant cost given by repeated \MG integrations. In typical usage, \texttt{PRAXIS} can be parallelized such that the run time is significantly reduced. 

\subsection{Analytic validation and interpretation of reachability classes}
\label{sec:analytic}

In this section, we highlight several analytic examples of SMEFT operator contributions that \texttt{PRAXIS} identifies to demonstrate the usability and also validate the findings.
We start with a few definitions needed for our analytic verifications; these include the bilinear covariant derivative,
\begin{equation}
    \left( \varphi^{\dagger} i \overleftrightarrow{D_{\mu}} \varphi \right) = \varphi^{\dagger} i \overrightarrow{D}_{\mu}\varphi + \mathrm{h.c.},
\label{eq:bilin}
\end{equation}
for which the explicit gauge-covariant terms are
\begin{equation}
    D_{\mu} = \displaystyle \partial_{\mu}  - i g_{s} T^{A}G_{\mu}^{A} - i g \frac{\tau^{I}}{2}W_{\mu}^{I} - i g' Y B_{\mu}\ ;
\end{equation}
$\varphi$ in Eq.~(\ref{eq:bilin}) represents the scalar field after electroweak symmetry breaking in unitary gauge,
\begin{equation}
    \varphi = \displaystyle \frac{1}{\sqrt{2}}
\begin{pmatrix}
0 \\
v+h
\end{pmatrix}\ ,
\end{equation}
while $\tau^{I}$ and $T^{A}$ are the Pauli and Gell-Mann matrices, and the $SU(3)$, $SU(2)_{L}$, and $U(1)_{Y}$ couplings are $g_{s}$, $g$, and $g'$, all respectively; $Y$ denotes hypercharge.

Following these preliminaries, we consider several typical cases in which dimension-6 operators are implicated in multiple electroweak processes which \texttt{PRAXIS} can consistently identify; for example, it is reasonable to expect that both $Z$-associated Higgs production, $pp \rightarrow Z h$, and neutral-current Drell-Yan, $pp \rightarrow \mu^{+} \mu^{-}$, might be sensitive to the interaction
\begin{eqnarray}
    \mathcal{Q}_{\varphi q}^{(1)} = \left( \varphi^{\dagger} i \overleftrightarrow{D_{\mu}} \varphi \right) \left(\bar{q}\gamma^{\mu} q \right)\ .
\end{eqnarray}
\texttt{PRAXIS} investigates this question with internal consistency via library queries of available operators in, {\it e.g.}, the SMEFTsim model implementation; as a {\it post hoc} validation, it is possible to confirm the operator contributions by hand. To illustrate for $\mathcal{Q}_{\varphi q}^{(1)}$,
we start by expanding the covariant derivative and keeping only relevant terms that survive multiplication by the lower-Higgs field component:
\begin{eqnarray*}
\varphi^{\dagger}i\overrightarrow{D}_{\mu}\varphi + \mathrm{h.c.} =  - \frac{1}{2}(v+h)^{2}\left( g W_{\mu}^{3} - g'B_{\mu}\right)
\end{eqnarray*}
Using $W_{\mu}^{3} = c_{\theta}Z_{\mu} + s_{\theta}A_{\mu}$ and $B_{\mu} = -s_{\theta}Z_{\mu} + c_{\theta}A_{\mu}$ and that $g c_{\theta} + g's_{\theta} = g_{Z}$ and $g s_{\theta} - g' c_{\theta} = 0$ one gets:
\begin{eqnarray} \left(\varphi^{\dagger}i\overrightarrow{D}_{\mu}\varphi + h.c.\right)(\bar{q}\gamma^{\mu} q) =  -\frac{g_{Z}}{2}Z_{\mu}(v+h)^{2}(\bar{q}\gamma^{\mu} q)\ ;
\end{eqnarray}
therefore the relevant pieces of $\mathcal{Q}_{\varphi q}^{(1)}$ for $p p \rightarrow Z h$ and $p p \rightarrow \mu^{+} \mu^{-}$ are those summarized in Table~\ref{tab:pp_phiq1}.
As can be seen in Table~\ref{tab:pp_phiq1}, the $Zhq\bar{q}$ contact interaction dominates the scaling $\approx E^{2}/\Lambda^{2}$ for the process $p p \rightarrow Z h$; in contrast, the $Zq\bar{q}$ coupling modification dominates the scaling $\approx v^{2}/\Lambda^{2}$ for the process $p p \rightarrow \mu^{+} \mu^{-}$.

\begin{table}[ht]
\centering
\begin{tabular}{|c|c|c|} 
\hline 
Term & Contribution & Scaling \\
\hline
$\displaystyle -\frac{g_{Z}}{2}v^{2}Z_{\mu}(\bar{q}\gamma^{\mu} q)$ & modifies $Zq\bar{q}$ coupling   & $v^{2}/\Lambda^{2}$\\ [2ex]
$-g_{Z}vhZ_{\mu}(\bar{q}\gamma^{\mu} q)$ &  $Zhq\bar{q}$ contact & $E^{2}/\Lambda^{2}$\\[2ex]
$\displaystyle -\frac{g_{Z}}{2}h^{2}Z_{\mu}(\bar{q}\gamma^{\mu}q)$ & does not contribute & --- \\
\hline 
\end{tabular}
\caption{Contributions of $\mathcal{Q}_{\varphi q}^{(1)}$ for various neutral current electroweak processes}
\label{tab:pp_phiq1} 
\end{table}

We continue our analytic validations with a second example, for which we take the purely bosonic operator; unlike $\mathcal{Q}^{(1)}_{\varphi q}$ above, this interaction enters both Drell-Yan and Higgs-strahlung processes only through the normalization of the Higgs field. In particular, we consider
\begin{eqnarray}
    \mathcal{Q}_{\varphi \Box} =(\varphi^{\dagger}\varphi)\Box(\varphi^{\dagger}\varphi)\ ;
\end{eqnarray}
\noindent because $\varphi^{\dagger}\varphi$ is a gauge-singlet combination, $\Box(\varphi^{\dagger}\varphi) = \partial_{\mu}\partial^{\mu}(\varphi^{\dagger} \varphi)$ resulting in:
\begin{eqnarray*}(\varphi^{\dagger}\varphi)\Box(\varphi^{\dagger}\varphi) = \frac{1}{2}(v+h)^{2}\left[ (\partial_{\mu}h)(\partial^{\mu}h) + (v+h)\Box h\right].
\end{eqnarray*}
Using the property 
\begin{eqnarray*}
    h^{n}\Box h = \partial_{\mu}(h^{n}\partial^{\mu}h) - n h^{n-1}(\partial_{\mu}h)(\partial^{\mu}h),
\end{eqnarray*} 
dropping total derivatives, and expanding the expression we can find 3 relevant terms as shown in Table~\ref{tab:pp_phibox}.

\begin{table}[ht]
\centering
\begin{tabular}{|c|c|c|} 
\hline 
Term & Contribution & Scaling \\
\hline
$-v^{2}(\partial_{\mu}h)(\partial^{\mu}h)$ & modifies Higgs kinetic term   & $v^{2}/\Lambda^{2}$\\ [2ex]
$-2vh(\partial_{\mu}h)(\partial^{\mu}h)$ &  does not contribute & ---\\[2ex]
$-h^{2}(\partial_{\mu}h)(\partial^{\mu}h)$ & does not contribute & --- \\
\hline 
\end{tabular}
\caption{Contributions of $\mathcal{Q}_{\varphi \Box}$ for various neutral current electroweak processes}
\label{tab:pp_phibox} 
\end{table}

For both the neutral current Drell Yan and associated Higgs production processes, the relevant term is the modified Higgs kinetic term. For the associated Higgs production process there is a single external Higgs leg and therefore the contribution goes as $v^{2} / \Lambda^{2}$. For neutral-current Drell-Yan, on the other hand, there is no external Higgs leg, such that $\mathcal{Q}_{\varphi\Box}$ enters only through Higgs-mediated dimuon production. Numerically, this is dominated by $gg \to h \to \mu^+\mu^-$ via the effective Higgs-gluon vertex of the model, and is therefore suppressed by $y_\mu^2$ and by the loop factor of that vertex rather than by the light-quark masses; the $q\bar{q}$-initiated contribution is smaller by a further two orders of magnitude (cf.\ $C_{u\varphi}$ in Figure~\ref{fig:pulls_dy}).

\begin{table*}[ht!]
    \centering
    \renewcommand{\arraystretch}{2}
    \begin{tabular}{|c|c|c||c|}
        \hline
        \multirow{2}{*}{Process} & \multicolumn{3}{c|}{Operators} \\ \cline{2-4}
         & $\mathcal{O}(E^{2}/\Lambda^{2})$ & $\mathcal{O}(v^{2}/\Lambda^{2})$ & Mass/Yukawa - suppressed \\ \hline
         $ p \,p \rightarrow \mu^+ \,\mu^-$ & \thead{$\mathcal{Q}_{\ell q}^{(1)}, \mathcal{Q}_{\ell q}^{(3)}$\\ $\mathcal{Q}_{eu}, \mathcal{Q}_{ed}$ \\ $\mathcal{Q}_{\ell u}, \mathcal{Q}_{\ell d}, \mathcal{Q}_{qe}$ }& \thead{$\mathcal{Q}_{\varphi \ell}^{(1)}, \mathcal{Q}_{\varphi \ell}^{(3)}, \mathcal{Q}_{\varphi e}$ \\$ \mathcal{Q}_{\varphi q}^{(1)}, \mathcal{Q}_{\varphi q}^{(3)}, \mathcal{Q}_{\varphi u}$\\$ \mathcal{Q}_{\varphi d}, \mathcal{Q}_{\varphi D}$ \\$\mathcal{Q}_{\varphi WB}, \mathcal{Q}_{\ell \ell}^{(1)}$} & \thead{$\mathcal{Q}_{\varphi \Box}, \mathcal{Q}_{e\varphi} , \mathcal{Q}_{u\varphi}, \mathcal{Q}_{d\varphi}, \mathcal{Q}_{eW},\mathcal{Q}_{eB}$ \\$ \mathcal{Q}_{uW}, \mathcal{Q}_{uB}, \mathcal{Q}_{dW}, \mathcal{Q}_{dB}, \mathcal{Q}_{\varphi G}$ \\ $\mathcal{Q}_{\ell e q d},  \mathcal{Q}_{\ell e q u}^{(1)}, \mathcal{Q}_{\ell e q u}^{(3)}$ } \\ \hline
        $ p \,p \rightarrow Z \,h$ & \thead{$\mathcal{Q}_{\varphi q}^{(1)}, \mathcal{Q}_{\varphi q}^{(3)}, \mathcal{Q}_{\varphi u}$ \\ $\mathcal{Q}_{\varphi d}$} & \thead{$\mathcal{Q}_{\varphi WB}, \mathcal{Q}_{\varphi \Box}, \mathcal{Q}_{\varphi D}$ \\ $\mathcal{Q}_{\varphi W}, \mathcal{Q}_{\varphi B}, \mathcal{Q}_{\varphi \ell}^{(3)}$ \\ $\mathcal{Q}_{\ell \ell}^{(1)}$} & \thead{$\mathcal{Q}_{u\varphi},\mathcal{Q}_{d\varphi},\mathcal{Q}_{uW},\mathcal{Q}_{uB},\mathcal{Q}_{dW},\mathcal{Q}_{dB}$} \\ \hline
    \end{tabular}
    \caption{For the operators $Q_{\varphi WB}, Q_{\varphi W}, Q_{\varphi B}$ the polarization of the outgoing final vector boson can produce different energy-scaling behavior from $v^{2}/\Lambda^{2}$ in the case of the longitudinal polarized $Z$ to $vE/\Lambda^{2}$ for a transversely polarized $Z$. However, because the transversely polarized amplitude cannot interfere with the dominant longitudinal SM amplitude, this contribution is suppressed at the cross section level.}
    \label{tab:processWCs}
\end{table*}

\section{Results}
\label{sec:results}
In this section we present the results of \texttt{PRAXIS} applied to a few representative examples of high-energy collider processes, illustrating the process dependence of the dimension-6 SMEFT operator reachability at $\mathcal{O}(\Lambda^{-2})$. In Figure~\ref{fig:wcmap}, \texttt{PRAXIS} creates a summary table organizing the operator mappings for twelve hadronic processes in $pp$ collisions, spanning electroweak $W/Z$ production, Higgs production, and top-quark pair production. For each process \texttt{PRAXIS} scans a basis of 60 Wilson coefficients which are admitted by their contribution through interference with the Standard Model amplitude.

An important feature of \texttt{PRAXIS} is the ability to isolate the dependence on fermion masses and Yukawa couplings. In the operator map appearing in Figure~\ref{fig:wcmap}, operators that contribute in the massless limit are distinguished from additional operators whose contributions come from nonzero masses and Yukawa couplings. This distinction is particularly relevant for chirality-flipping interactions, including dipole, Yukawa-like, and scalar or tensor four-fermion operators.
Although the interference contributions associated with these interactions are strongly suppressed, they are nevertheless non-vanishing and thus remain distinct from operators which simply do not contribute under a specified input theory card.
For this reason, the resulting maps mainly provide information about the operator structure of the SMEFT interactions, and do so without imposing arbitrary thresholds on their numerical magnitude.

In the following numerical case studies, we take $\Lambda = 1$ TeV and the default \MG collider configuration, \textit{i.e.}, $pp$ collisions at $\sqrt{s} = 13$ TeV with generation-level cuts of $p_T > 10$ GeV, $|\eta| < 2.5$, and $\Delta R_{\ell\ell} > 0.4$ on charged leptons and $p_T > 20$ GeV, $|\eta| < 5$ on jets; no cut is placed on the dilepton invariant mass. We compute the integrated interference cross section contribution for each single-coefficient insertion at $\mathcal{O}(\Lambda^{-2})$. The calculated interference contributions are normalized to the corresponding Standard Model cross section, providing a measure of the relative response to each operator under a set of fixed simulation conditions rather than a direct experimental constraint on the Wilson coefficients.

In Table~\ref{tab:processWCs} we show the resulting output from \texttt{PRAXIS} for the neutral current Drell-Yan process and associated Higgs production organized by their expected interference scaling. The operator sets agree with selection rules for Standard Model dimension-6 interference~\cite{noninterference}, while also making transparent the role of fermion-mass effects in promoting otherwise suppressed operators into the reachable set. We detail a more extensive list of operators for a multitude of processes in~\ref{sec:appA} separating out the massless {\it vs}.~massive light-fermion contributions.

The operator mappings in Figure~\ref{fig:wcmap} reveal distinct patterns expected from the combined phenomenological literature across the different classes of collider processes. Electroweak production channels probe modifications to gauge-fermion interactions and, in the case of Drell-Yan, semileptonic four-fermion operators, while Higgs-associated production introduces additional contributions from bosonic operators and Higgs–fermion contact interactions. In contrast, top-quark pair production accesses a broader set of strong-interaction and four-quark operators. These differences illustrate the complementary information available from different scattering channels which is sought after with modern SMEFT global analyses. To investigate these features in detail, we focus on two representative processes: neutral-current Drell-Yan production of a muon pair, $pp\rightarrow\mu^+\mu^-$, and associated Higgs production, $pp\rightarrow Zh$, examining their interference contributions and the effects of retaining nonzero fermion masses and Yukawa couplings.

\subsection{Case Study: neutral current Drell-Yan}
\label{sec:examples}

\begin{figure}[!t]
    \centering

    \includegraphics[width=\columnwidth]
    {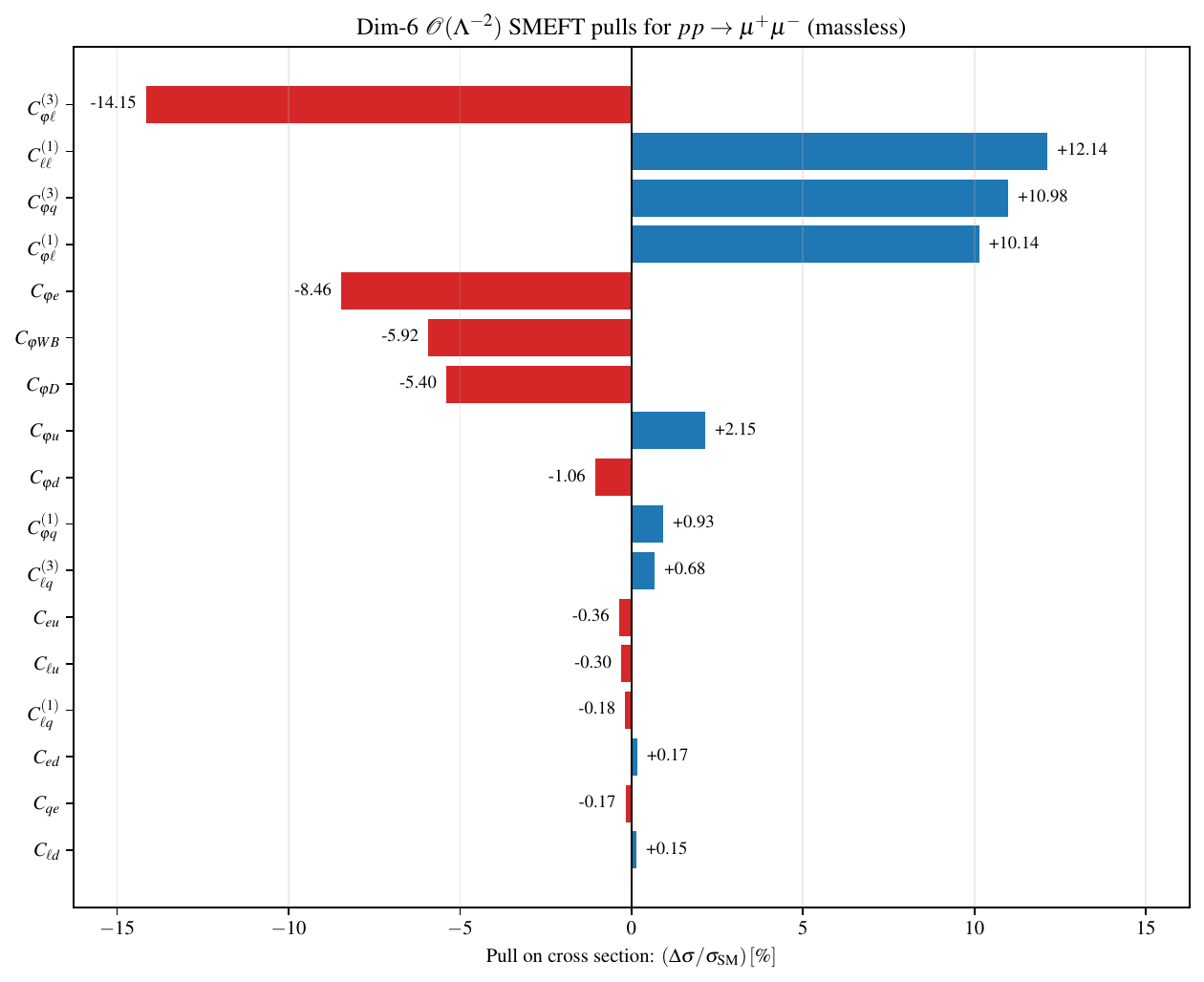}

    \vspace{0.5em}

    \includegraphics[width=\columnwidth]
    {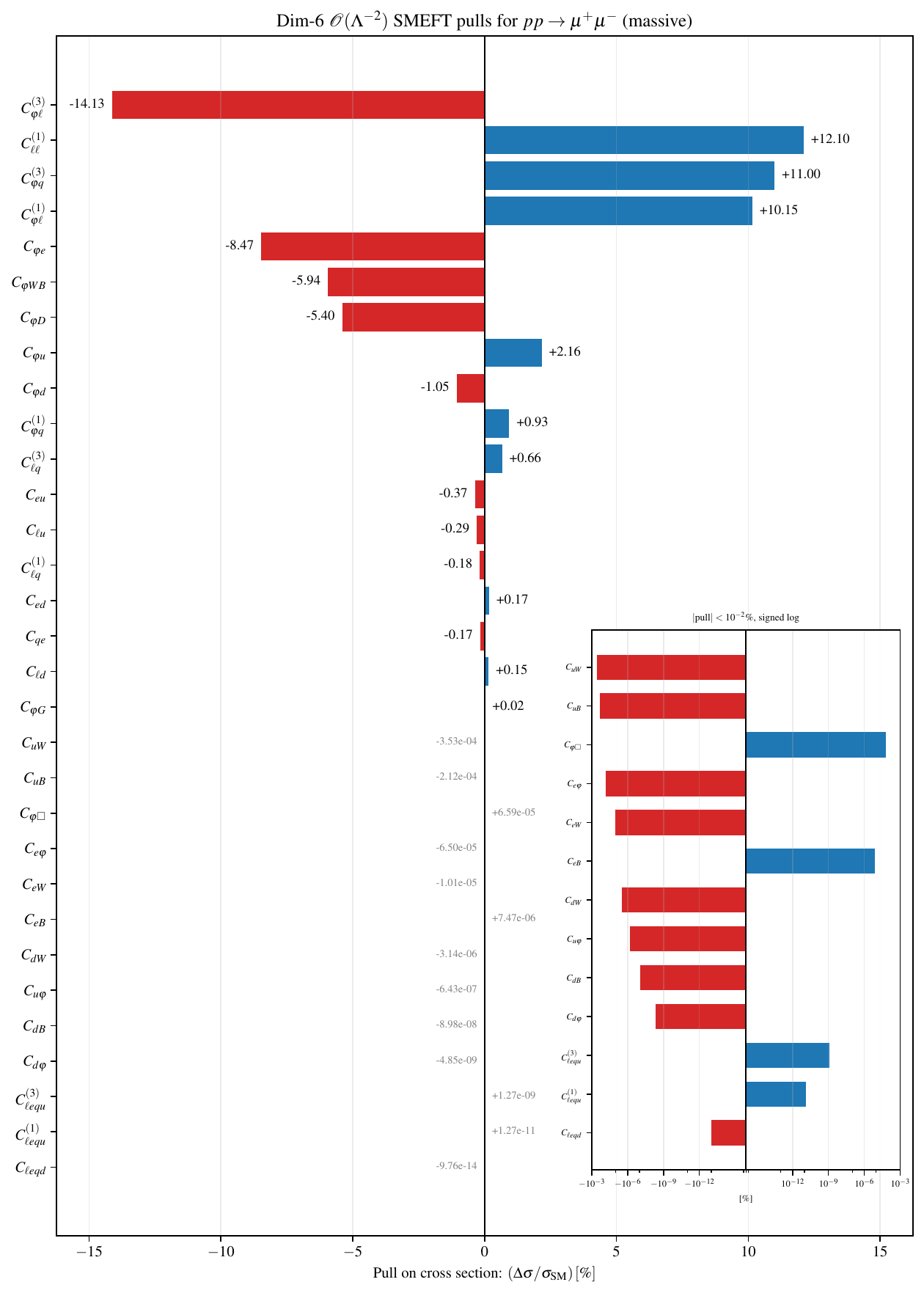}

    \caption{
    Pull on the Standard Model cross section for the neutral-current
    Drell--Yan process, $pp\to\mu^+\mu^-$, from individual SMEFT
    Wilson coefficients with $C_i=1$ at
    $\mathcal{O}(\Lambda^{-2})$.
    The upper panel shows the massless-fermion limit, while the lower
    panel retains non-zero fermion masses and Yukawa couplings.
    }
    \label{fig:pulls_dy}
\end{figure}

As a first representative case study of \texttt{PRAXIS}, we investigate the neutral current Drell-Yan process $p p \rightarrow \mu^{+} \mu^{-}$ which provides access to a large set of dimension-6 SMEFT interactions, including modifications to the electroweak gauge-fermion couplings and semileptonic four-fermion contact interactions. In Figure~\ref{fig:pulls_dy} we show the relative interference contributions denoted as $\Delta\sigma /\sigma_{\mathrm{SM}}$, for each operationally reachable Wilson coefficient, comparing the massless-fermion limit with nonzero fermion masses and Yukawa couplings.

In the massless limit, \texttt{PRAXIS} identifies 17 operators which contribute at $\mathcal{O}(\Lambda^{-2})$. The largest corrections come from the modification of the electroweak currents and the input electroweak parameters. In particular $\mathcal{Q}_{\varphi \ell}^{(3)}$, $\mathcal{Q}_{\ell \ell}^{(1)}$, $\mathcal{Q}_{\varphi q}^{(3)}$, and $\mathcal{Q}_{\varphi \ell}^{(1)}$ all produce corrections above $10\%$ for the chosen reference Wilson coefficient. Whereas the semileptonic four-fermion operators, despite an energy-enhanced contribution scaling as $\mathcal{O}(E^{2}/\Lambda^{2})$, produce much smaller corrections to the integrated cross section under the selected kinematic conditions. This confirms that \texttt{PRAXIS} highlights a subtle point in SMEFT phenomenology, that the relative magnitude of an operator's contribution not only depends on the characteristic energy scaling, but also on the phase space over which the observable is integrated. 

Extending the analysis by turning on the fermion masses and Yukawa couplings extends the reachable set from 17 to 31 operators, introducing contributions from additional dipole, Yukawa-like, and scalar/tensor four-fermion interactions. As shown in the lower panel of Figure~\ref{fig:pulls_dy}, these contributions are strongly suppressed relative to the dominant corrections in the massless limit. The largest relative correction is from $\mathcal{Q}_{\varphi G}$ which has a correction on the order of $10^{-2}\%$ through $gg \to h \to \mu^+\mu^-$, involving the muon Yukawa coupling and the effective Higgs-gluon vertex of the model. The remaining mass- and Yukawa-dependent contributions are significantly smaller on the order of less than $10^{-3}\%$. The inset, plotted in signed-logarithmic coordinates, emphasizes this hierarchy distinguishing between operators whose contributions are suppressed and those which are absent under the massless approximation. Also notice that the leading interference contributions remain unchanged within the Monte Carlo integration precision between the massless and massive calculations. This neutral current Drell-Yan example therefore illustrates how \texttt{PRAXIS} can identify suppressed SMEFT interactions separating them from contributions which are operationally absent.

\subsection{Case Study: Higgs-strahlung}
\label{sec:zh}
\begin{figure}[!t]
    \centering

    \includegraphics[width=\columnwidth]
    {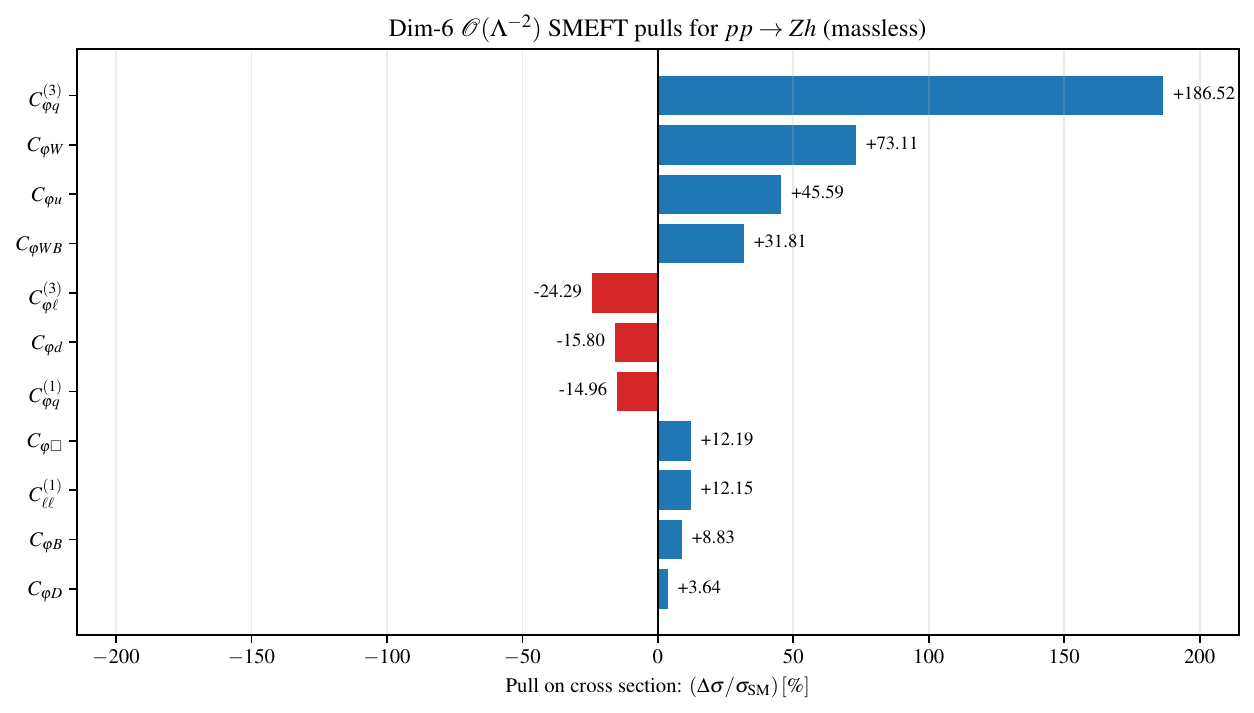}

    \vspace{0.5em}

    \includegraphics[width=\columnwidth]
    {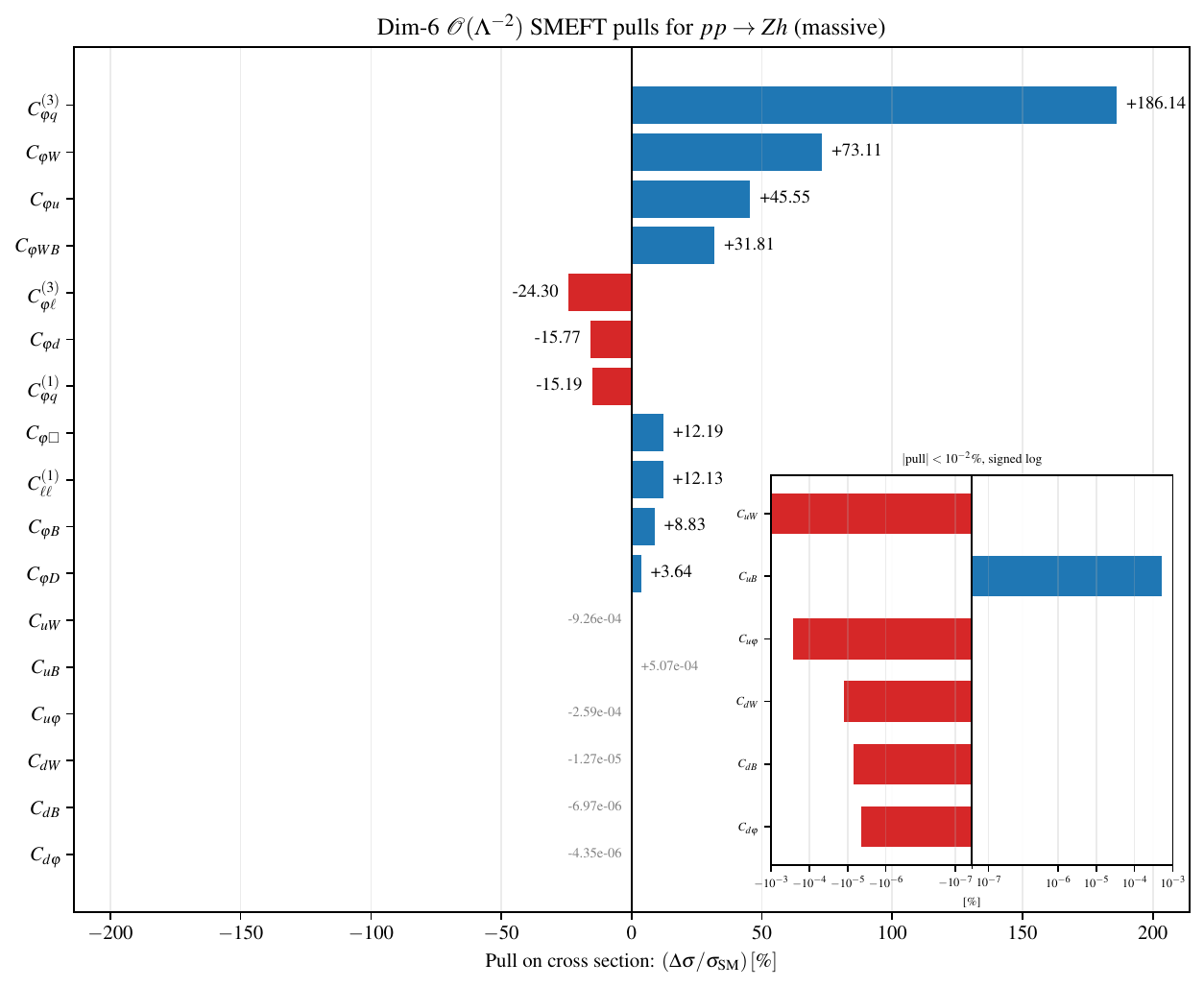}
    \caption{
    Pull on the Standard Model cross section for associated Higgs
    production, $pp\to Zh$, from individual SMEFT Wilson coefficients
    with $C_i=1$ at $\mathcal{O}(\Lambda^{-2})$.
    The upper panel shows the massless-fermion limit, while the lower
    panel retains non-zero fermion masses and Yukawa couplings.
    }
    \label{fig:pulls_zh}
\end{figure}

As a second representative case study using \texttt{PRAXIS}, we consider the associated Higgs production with a neutral electroweak boson, or Higgs-strahlung process, $pp \rightarrow Zh$. This process is a complementary probe of SMEFT interactions to the NCDY process, particularly through additional dimension-6 structures which modify the electroweak quark current through contact interactions of the form $qqZh$. These interactions generate energy-enhanced contributions to the scattering amplitude, while additional bosonic operators modify the electroweak and Higgs interactions. In Figure~\ref{fig:pulls_zh}, we present the relative interference corrections, as in Figure~\ref{fig:pulls_dy}, for the massless and massive fermion configurations.  

In the massless limit, \texttt{PRAXIS} identifies 11 contributing operators at $\mathcal{O}(\Lambda^{-2})$, with the largest contributions coming from $\mathcal{Q}_{\varphi q}^{(3)}$, $\mathcal{Q}_{\varphi W}$, $\mathcal{Q}_{\varphi u}$, and $\mathcal{Q}_{\varphi W B}$. For the chosen unity reference Wilson coefficients, these operators produce relative corrections of orders $10^{2}$ and $10^{1}$. In particular, the largest contribution from $\mathcal{Q}_{\varphi q}^{(3)}$ reflects the additional Higgs-associated contact interactions which can produce energy-enhanced effects beyond modifications to the $Zq\bar{q}$ vertex. The next largest contributions from the bosonic operators $\mathcal{Q}_{\varphi W}$ and $\mathcal{Q}_{\varphi W B}$ demonstrate the sensitivity of this process to modification of the electroweak gauge boson-Higgs interactions. Compared with the neutral current Drell-Yan process, where the dominant corrections are primarily from modifications to the electroweak currents and input parameters, Higgs-strahlung exhibits a substantially larger interference correction under the same normalization scheme.

We note the large interference contributions for certain operators, mainly $\mathcal{Q}_{\varphi q}^{(3)}$, which exceed $100\%$ of the Standard Model. These relative contributions represent the linear response of the cross section with $C_i=1$ and $\Lambda=1$ TeV. For Wilson coefficients where the interference correction becomes comparable to or exceeds the Standard Model contribution, higher-order terms in the EFT expansion, including dimension-6 squared and dimension-8 interference contributions at $\mathcal{O}(\Lambda^{-4})$, may no longer be neglected due to EFT validity considerations. The purpose of the present calculation is to identify the operator-dependent interference structure and characterize its relative magnitude rather than establish EFT validity over the parameter space. Systematic inclusion of higher-order corrections is well-motivated and left for future work.

If one retains the nonzero fermion masses and Yukawa couplings, \texttt{PRAXIS} finds an extended operator reachability set from 11 to 17 total operators, including additional quark dipole and Yukawa-like interactions. As shown in the lower panel of Figure~\ref{fig:pulls_zh}, these contributions are very strongly suppressed relative to the leading electroweak and bosonic operators. The largest contributions coming from $\mathcal{Q}_{uW}$ and $\mathcal{Q}_{uB}$ are on the order of $10^{-3}\%$, with the remaining contributions even further suppressed. In contrast to the NCDY case, the $Zh$ results show a pronounced separation between the massless and mass-dependent contributions, with more than three orders of magnitude distinguishing the two classes.

\begin{figure*}[!ht]
    \centering
    \includegraphics[width=\linewidth]{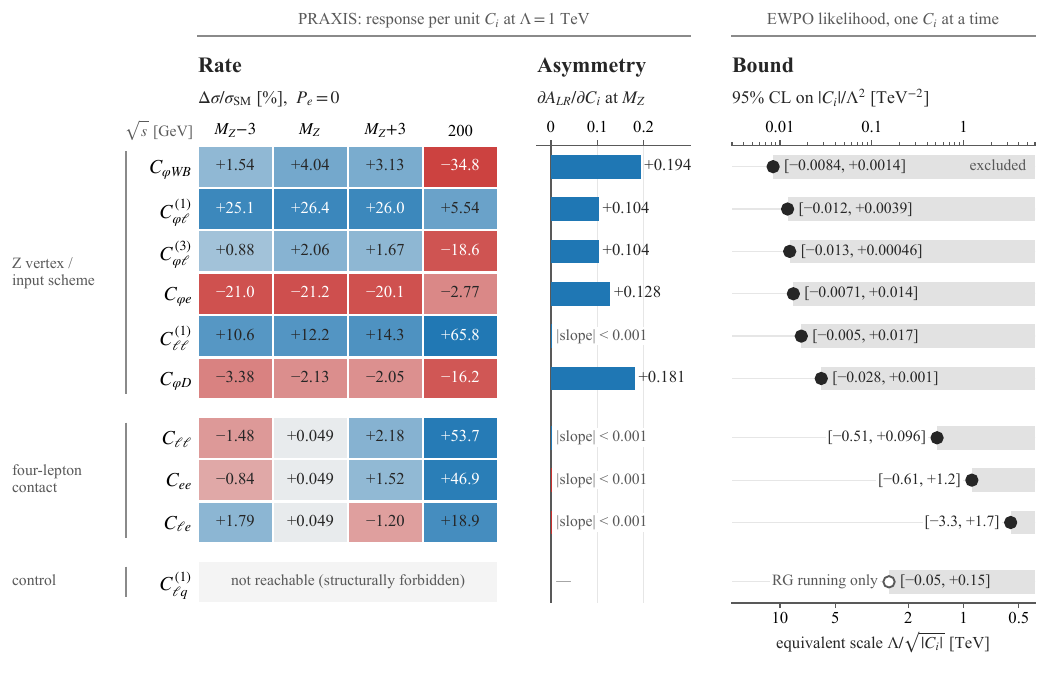}
    \caption{Application of \texttt{PRAXIS} to $e^{+}e^{-} \rightarrow \mu^{+}\mu^{-}$ and subsequent determination of SMEFT constraints in a scripted chain of the kind an agent would invoke. Left: Relative interference contributions to the unpolarized Standard Model cross section, expressed as a percentage for $C_{i} = 1$ and $\Lambda = 1$ TeV, evaluated at four center-of-mass energies spanning the $Z$-pole resonance and the LEP2 regime. Center: Linear response of the left-right polarization asymmetry to each Wilson coefficient at $\sqrt{s} = M_{Z}$. Right: Individual 95\% confidence intervals obtained from the likelihood routines within the precision electroweak package \texttt{smelli}~\cite{smelli}, with all remaining Wilson coefficients fixed to zero. The corresponding lower bounds on the effective scale \(\Lambda/\sqrt{|C_i|}\) are determined from the endpoint of each confidence interval having the largest absolute magnitude. The nine reachable operators are grouped according to their contributions through the Z vertex or input scheme modifications or four-lepton contact interactions. The semileptonic operator $\mathcal{Q}_{\ell q}^{(1)}$ with its corresponding Wilson coefficient is included as a control, illustrating the distinction between direct tree-level reachability and indirect sensitivity through RG evolution, which is also the origin of the four-lepton bounds shown.}
    \label{fig:lep}
\end{figure*}

The differences between Figs.~\ref{fig:pulls_dy} and \ref{fig:pulls_zh} illustrate how different collider processes can exhibit different hierarchies of SMEFT contributions for operators common to both channels --- highlighting the need for complementarity of heterogeneous observables in global SMEFT analyses, including in possible extensions to simultaneous fits alongside parton densities~\cite{pdfsmeft1,pdfsmeft2,DasBakshi:2026tkq}.

\subsection{Case study: lepton-collider observables and agentic workflows}
\label{sec:leptons}

An additional motivation for the development of \texttt{PRAXIS} is the availability of computationally grounded tools for emerging agentic workflows in theoretical particle physics. In particular, identifying the SMEFT operator content of a given process constitutes a natural intermediate task in more comprehensive phenomenological analyses, and the modular structure of \texttt{PRAXIS} as a collection of persistent Python routines, with matrix-element generation and numerical integration delegated to \MG, is intended to allow this calculation to be invoked directly by an LLM-based agent. As an illustration of the corresponding chain, rather than a demonstration of autonomous operation, we script the sequence such an agent would execute for a representative lepton-collider process: \texttt{PRAXIS} is first called to determine the reachable operator content, and the returned dictionary is then passed to a likelihood of electroweak precision observables~\cite{smelli,flavio,wilson}. In this manner, the result of the initial theoretical calculation determines the scope of the subsequent computational task.

The reachability criterion of Eq.~(\ref{eq:decision}) is not specific purely to
initial states involving hadrons only; in fact, given that lepton colliders generally offer a clean(er) setting in which the
energy dependence of each contribution can be isolated without a convolution
over parton luminosities, they in many respects provide an advantageous environment to perform an array of electroweak tests and New Physics searches.
These considerations have substantially motivated the recommendation for a $10$~TeV muon collider as well as the re-visitation of historical lepton colliders, including LEP and SLD~\cite{Cheng:2026zvl}.
We therefore apply \texttt{PRAXIS} to a representative $e^+e^-$ process,
$e^+e^- \to \mu^+\mu^-$, as a demonstration --- taking four center-of-mass
energies to explore the corresponding energy dependence of the Wilson coefficient
sensitivities: at the $Z$-pole, at $\sqrt{s} = M_Z \pm 3$~GeV, and at
$\sqrt{s} = 200$~GeV, representative, respectively, of the LEP and SLD pole programs and of
LEP2~\cite{ALEPH:2005ab,ALEPH:2013dgf}.
In addition to the unpolarized rate,
we also assess the linear response of the left-right asymmetry,
$\partial A_{LR}/\partial C_i$, specifically at the $Z$-pole.
These runs set the beam energies and the electron polarization explicitly and require $|\cos\theta|\!<\! 0.9$; the $Z$ width is held fixed and initial-state radiation is not included.

We display the result of this series of \texttt{PRAXIS} runs in Figure~\ref{fig:lep}, distinguishing between the constraints from the cross sections and rates, asymmetry information, and the associated SMEFT bounds over three panels.

As with previously explored processes, \texttt{PRAXIS} returns a set of reachable operators, identifying nine of relevance to $e^+e^- \to \mu^+\mu^-$; these in turn separate into two
classes with qualitatively distinctive energy profiles. The first of these classes modifies the
$Z\ell\ell$ vertices or electroweak inputs:
$\mathcal{Q}_{\varphi\ell}^{(1)}$, $\mathcal{Q}_{\varphi\ell}^{(3)}$,
$\mathcal{Q}_{\varphi e}$, $\mathcal{Q}_{\varphi D}$,
$\mathcal{Q}_{\varphi WB}$, and $\mathcal{Q}_{\ell\ell}^{(1)}$.
Notably, the responses of the pure vertex operators, $\mathcal{Q}^{(1)}_{\varphi \ell}$ and $\mathcal{Q}_{\varphi e}$, are
essentially flat across the $Z$-resonance region; on the other hand, these become more diluted at higher energies
(200~GeV) for which photon exchange is no longer subdominant; the remaining
operators of this class, which enter through the electroweak inputs,
instead grow in magnitude away from the pole. The second class
comprises the four-lepton contact interactions, namely, $\mathcal{Q}_{\ell\ell}$,
$\mathcal{Q}_{ee}$, and $\mathcal{Q}_{\ell e}$. At the pole itself, the resonant
amplitude is purely imaginary, so its interference with a real contact
amplitude vanishes; what survives is the interference with photon exchange,
which is helicity-blind in the unpolarized rate. As a consequence, the three
contact operators return a consistent response of $+0.049\%$ at
$\sqrt{s}=M_Z$, with the sign of this response shifting across the pole. Specifically, $\mathcal{Q}_{\ell e}$ behaves
opposingly relative to the other two (reflecting $g_L^\ell g_R^\ell < 0$), and ultimately grows to
tens of percent at 200~GeV as expected given the $\hat{s}/\Lambda^2$ scaling.

We note that several entries can be fixed analytically and therefore serve to provide closed tests of the
pipeline. For instance, in the $\{M_W, M_Z, G_F\}$ scheme, a shift in $G_F$ rescales the
electroweak cross section uniformly, such that $C_{\varphi\ell}^{(3)}$ must differ from
$C_{\varphi\ell}^{(1)}$ by $-4v^2/\Lambda^2 (= -24.2\%)$ at every energy probed in Figure~\ref{fig:lep}, much as we
observe.
We also underscore the fact that this closure test occurs at fixed $\Gamma_Z$ and is therefore not a statement about the measured peak cross section, which goes as $\Gamma_{ee} \Gamma_{\mu\mu}/\Gamma^2_Z$, and wherein the explicit $G_F$ dependence cancels.
Moreover, the operator $\mathcal{Q}_{\ell\ell}^{(1)}$ enters the processes both through
$G_F$ and via the same contact structure as
$\mathcal{Q}_{\ell\ell}$ owing to a Fierz rearrangement; as a result, its response is reproduced for all four energies appearing in Figure~\ref{fig:lep} (left) by summing
$2v^2/\Lambda^2 = 12.1\%$ with the respective $\mathcal{Q}_{\ell\ell}$ entries; the
constant term coincides with the value found for the hadronic processes above. In the case of the asymmetry, the $G_F$ shift
cancels, such that $C_{\varphi\ell}^{(1)}$ and $C_{\varphi\ell}^{(3)}$ have equal
slopes, $C_{\ell\ell}^{(1)}$ has none, and the contact operators decouple on
the pole. The slopes for $C_{\varphi\ell}^{(1,3)}$ and $C_{\varphi e}$ agree
with the tree-level expression for $A_e$ in terms of
$g_{L,R}^\ell$ with $s_W^2 = 1 - M_W^2/M_Z^2$, including their ratio
$-g_L^\ell/g_R^\ell \simeq 1.24$.

\begin{table*}[t]
  \centering
  \renewcommand{\arraystretch}{1.35}
  \begin{tabular}{|c|c|c||c|}
    \hline
    \multirow{2}{*}{Process} & \multicolumn{3}{c|}{Operators} \\
    \cline{2-4}
      & $\mathcal{O}(E^2/\Lambda^2)$
      & $\mathcal{O}(v^2/\Lambda^2)$
      & Mass/Yukawa - suppressed \\
    \hline\hline
    $pp\to\mu^+\mu^-$
      & \makecell{
          $\mathcal{O}_{lq}^{(1)},\ \mathcal{O}_{lq}^{(3)}$ \\
          $\mathcal{O}_{eu},\ \mathcal{O}_{ed}$ \\
          $\mathcal{O}_{lu},\ \mathcal{O}_{ld}$ \\
          $\mathcal{O}_{qe}$
        }
      & \makecell{
          $\mathcal{O}_{HWB},\ \mathcal{O}_{HD},\ \mathcal{O}_{ll}'$ \\
          $\mathcal{O}_{Hl}^{(1)},\ \mathcal{O}_{Hl}^{(3)},\ \mathcal{O}_{He}$ \\
          $\mathcal{O}_{Hq}^{(1)},\ \mathcal{O}_{Hq}^{(3)}$ \\
          $\mathcal{O}_{Hu},\ \mathcal{O}_{Hd}$
        }
      & \makecell{
          $\mathcal{O}_{eW},\ \mathcal{O}_{eB}$ \\
          $\mathcal{O}_{uW},\ \mathcal{O}_{uB},\ \mathcal{O}_{dW},\ \mathcal{O}_{dB}$ \\
          $\mathcal{O}_{ledq},\ \mathcal{O}_{lequ}^{(1)},\ \mathcal{O}_{lequ}^{(3)}$ \\
          $\mathcal{O}_{eH},\ \mathcal{O}_{uH},\ \mathcal{O}_{dH},\ \mathcal{O}_{H\Box}$
        } \\
    \hline
  \end{tabular}
  \caption{\textbf{\texttt{Claude Fable 5.1} generated output (including table caption)}. Dimension-six Warsaw-basis operators contributing to neutral-current
  Drell--Yan at tree level and LO in QCD under the $U(3)^5$ (SMEFTsim U35)
  flavor assumption. The first two columns give the leading high-energy scaling
  of the interference with the SM in the massless-quark, vanishing-Yukawa limit;
  the last column collects operators whose interference vanishes in that limit
  and is suppressed by $m_f$ and/or $y_f$. $\mathcal{O}_{ll}'$ denotes the
  $\delta_{pt}\delta_{rs}$ flavor structure entering $G_F$. $\mathcal{O}_{HD}$
  also enters the last column through Higgs exchange.}
  \label{tab:dy_smeft_ops}
\end{table*}

Lastly, the right-hand panel of Figure~\ref{fig:lep} illustrates the use of this output as a preprocessing layer. For each reachable coefficient, we evaluate the electroweak precision likelihood of \texttt{smelli}~\cite{smelli} to extract a single-parameter 95\% CL interval, with the coefficients specified at 1~TeV and evolved to the electroweak scale at one loop. The bounds separate along the same line as the reachable set, though for a reason which should be stated carefully. The six vertex and input-scheme operators enter the pole observables at tree level and are constrained at $|C_i|/\Lambda^2 \sim 10^{-2}~\mathrm{TeV}^{-2}$. The three four-lepton operators, to which the pole responds only through the photon term, are bounded 30--300 times more weakly, and then only through one-loop running into the vertex operators, the likelihood containing no off-pole data. The same mechanism bounds $\mathcal{Q}_{\ell q}^{(1)}$, which admits no tree-level contribution to a purely leptonic scattering process and is correctly returned as unreachable. We note that this likelihood is formulated in the $\alpha$ input scheme, such that its bounds on the input-scheme operators are not directly comparable, coefficient by coefficient, with the $M_W$-scheme responses of the left-hand panels. This case marks the boundary of the present criterion: tree-level reachability at fixed order identifies the operators to which an observable responds directly, and is not a statement that the remaining coefficients are unconstrained.

\begin{promptbox}[float=!ht, label={box:claude_prompt}]
    {Claude SMEFT operator baseline}

For neutral-current Drell--Yan production
($pp \to \mu^+\mu^-$), identify all dimension-six
SMEFT operators in the Warsaw basis, using the
$U(3)^5$ approximate symmetry associated with
the SMEFTsim implementation, that contribute
at tree level and LO in QCD.

Compare two scenarios:

(1) massive quarks with nonzero Yukawa couplings, and 

(2) massless quarks and vanishing Yukawa couplings.

Present a table listing each operator, its physical
contribution, whether it contributes in each
scenario, and its leading high-energy scaling
with $\hat{s}$ or $v$, including any mass or
Yukawa suppression.

Work through $\mathcal{O}(1/\Lambda^2)$ only,
include contributions from nonzero interference
with the SM. State any assumptions and distinguish
amplitude scaling from cross-section scaling.
\end{promptbox}

\subsection{Frontier AI model comparison}
\label{sec:llm}
To establish a direct frontier LLM baseline, we provided \texttt{Claude Fable 5.1} with the prompt in Prompt~\ref{box:claude_prompt}, requesting the relevant Warsaw-basis SMEFT operators and their leading energy scaling under both massive- and massless-quark assumptions. Comparing Tables~\ref{tab:processWCs} and \ref{tab:dy_smeft_ops}, we find substantial agreement in both the identified operator content and the corresponding classification of interference contributions. The sole discrepancy in operator content concerns \(\mathcal{Q}_{\varphi G}\), which \texttt{PRAXIS} identifies through the Higgs-mediated subprocess \(gg\rightarrow h\rightarrow\mu^+\mu^-\). This contribution arises through the effective Higgs–gluon interaction retained in the underlying model implementation, for which the corresponding Standard Model interaction is loop-induced and therefore absent in a strictly tree-level treatment.

While the agreement between these results is encouraging, we stress that the discrepancy associated with \(\mathcal{Q}_{\varphi G}\) highlights a subtlety in the application of frontier language models to phenomenological analyses. In particular, the operator content inferred from theoretical considerations alone may differ from that realized within a specific computational implementation.
While both results are correct within their respective theoretical assumptions, inadvertently mixing these assumptions across successive stages of an agentic workflow can introduce inconsistencies that propagate throughout the analysis. This observation motivates the availability of dedicated and validated computational tools such as \texttt{PRAXIS} to establish the relevant operator content directly from the underlying theory implementation with human governance.

\section{Conclusions}
\label{sec:conclusion}
The foregoing study represents a systematic attempt to settle by direct and reproducibly automated calculation a question which has often and traditionally been addressed through {\it ad hoc} appeals to selection rules, power counting, and accumulated experience --- namely, which dimension-6 SMEFT operators a given measurement is able to constrain.
Rather than undertaking a comprehensive global analysis or extending to higher perturbative orders, we have instead restricted our study to the leading $\mathcal{O}(\Lambda^{-2})$ interference between the SM and single insertions of the 60 CP-even Warsaw-basis operators of the $U(3)^5$-symmetric SMEFT, developing \texttt{PRAXIS} as the means of determining  whether the necessary Standard Model interference(s) are present under explicitly stated theory assumptions and in a process-specific manner.
As such, we have applied \texttt{PRAXIS} to twelve hadronic processes typical of the LHC as
well as to the lepton-scattering process $e^+e^- \to \mu^+\mu^-$; in the latter case, we canvass a range of representative energies
characteristic of the LEP and SLD programs.

The principal theoretical conclusion of this study is the fact that the operator basis separates into three physically distinct
classes for each process. The ensuing collection of classes consists of those operators which interfere with the SM in the massless limit, the ones which are
admitted only through chirality flips, and those for which no contribution
exists at this order.
By this we mean that the smallness of an operator's effect and its formal absence are theoretically distinct conditions; it is this distinction which \texttt{PRAXIS} is capable of isolating through the fermion-mass and Yukawa switches built into operator scans. 
In fact, the intermediate class is far from negligible in extent: the reachable set grows from 17 to 31 operators in neutral-current Drell-Yan and from 11 to 17 in $Zh$ production once masses and Yukawa couplings are restored, with the associated responses spanning more than ten orders of magnitude below the leading terms. A closely related observation is that the hierarchy among reachable operators is ultimately a property of the observable rather than of the operator. In inclusive Drell-Yan, the energy-enhanced semileptonic contact interactions
shift the rate at only the sub-percent level per unit coefficient, whereas vertex and input-parameter corrections exceed 10\%; in $Zh$, on the other hand, this ordering is inverted, with the $qqZh$ contact term generated by $\mathcal{Q}^{(3)}_{\varphi q}$ dominating.
Our lepton-collider study
isolates the underlying mechanism for the behavior noted above --- at the $Z$ pole, the four-lepton operators decouple from the resonant amplitude and respond at $0.05\%$, yet reach tens of percent at $\sqrt{s} = 200$~GeV.
Crucially, the \texttt{PRAXIS} output satisfies a number of exact relations fixed by the electroweak input scheme: the $G_F$ shift appears as a common $2v^2/\Lambda^2$ in Drell-Yan, $Zh$, and $e^+e^- \to \mu^+\mu^-$ alike; $C^{(3)}_{\varphi\ell}$ and $C^{(1)}_{\varphi\ell}$ differ by a fixed offset at every energy; and the
asymmetry slopes reproduce the tree-level $Z\ell\ell$ couplings.
These relations help to closely anchor the framework to analytic benchmarks rather than to the internal consistency of a simulation chain alone.

At the same time, we point out that the calculations in \texttt{PRAXIS} also serve to delineate their own limits. Namely, reachability as deployed in our study here holds at a given fixed order and for a specific set of observables; both of these qualifications are physically meaningful.
For example, an operator admitting no tree-level diagram may nevertheless be bounded through renormalization-group mixing, as is the case for $\mathcal{Q}^{(1)}_{\ell q}$ in purely leptonic scattering. On the other hand, $\mathcal{Q}_{\varphi G}$ enters the Drell-Yan fiducial region through $gg \to h \to \mu^+\mu^-$, with this channel lying beyond leading order in QCD; \texttt{PRAXIS} surfaces this through the effective Higgs-gluon vertex of the underlying model, whereas a strict tree-level analysis would exclude this.

Any statement that an operator does or does not contribute is thus obtained for a specific perturbative order, flavor ansatz, and region of phase space. We emphasize that, although this dependence introduces a degree of conditionality, the advantage of our calculation is that this is made explicit through controllable scans.
We have illustrated this construction both by deploying the reachable set as a pre-processing stage directing queries to an electroweak precision likelihood, and also through a baseline comparison against a frontier language model.
The latter exercise reproduces the tree-level operator content within Drell-Yan, differing only where the perturbative order is at issue and underscoring the subtle differences which can emerge without a stable theoretical-computational core.

{\sloppy
\texttt{PRAXIS} is minimal by design, consisting of an easily steerable orchestration layer built over \texttt{MadGraph5\_aMC@NLO} and \texttt{SMEFTsim}. This structure toggles single Wilson coefficients in succession in order to return a process-keyed dictionary in a manner that makes internal theory assumptions like operator bases, assumed flavor symmetries, input schemes, and mass treatments legible as explicit inputs for the sake of interpretability and reproducibility.
To this end, \texttt{PRAXIS} modules and validation routines are persistent rather than generated on demand; this property allows an LLM orchestrator or more extended agentic pipeline to call \texttt{PRAXIS} routines without intervening stochastically inside the underlying theory calculation.
\par}

A number of further extensions of this work also suggest themselves. Arguably first among these is the passage to $\mathcal{O}(\Lambda^{-4})$, whereat operators forbidden from interfering at leading power first become reachable through squared dimension-6 terms and dimension-8 interference with the SM~\cite{dim8a,dim8b}; beyond this, a worthwhile extension would entail inclusion of renormalization-group running and NLO QCD corrections, as these would help close the gaps identified above; in addition, the relaxation of the $U(3)^5$ and CP-even assumptions taken in this first study would afford a wider exploration of richer flavor structures.
Differential information --- {\it e.g.}, invariant-mass
or angular distributions --- would in turn promote the present
process-level maps to maps over phase space, while the systematic
revisitation of LEP and SLD data~\cite{Cheng:2026zvl}, together with
prospective lepton colliders, offers pole and off-pole measurements whose
complementary operator content is precisely that resolved in
Figure~\ref{fig:lep}. Finally, this study suggests that a future symbiosis
between computed primitives of this kind and the foundation models and
agentic systems now emerging in theoretical
physics~\cite{DasBakshi:2025dcg,Bakshi:2025fgx} may prove crucial to the reliability of the
latter --- with operator reachability, established systematically across
the dimension-6 basis, representing one such primitive.

\begin{acknowledgements}
We are grateful to Supratim Das Bakshi for helpful discussions, critical comments on this work, and feedback on the \texttt{PRAXIS} packages.
We also thank members of CTEQ for helpful discussions on the subtleties of uncertainty definitions for global analyses related to the calculations shown in this study.
This work at Argonne National Laboratory was supported by the U.S.~Department of Energy under contract DE-AC02-06CH11357.
In part, aspects of this work --- especially those related to the development and optimization of theoretical tools for agentic AI --- were carried out in the context of the Genesis Mission, through the HEP
pilot project Knowledge Extraction. We are grateful to
Katrin Heitmann and other collaborators on
this project.

The authors consulted Claude Fable~5.1 and 5.2 and GPT-6.2 and 6.3 Astra for
editorial assistance with the manuscript and for targeted exploration
and optimization of the codebase; the end-to-end conception,
theoretical development, and results of this work are solely the
authors' own, and the manuscript was written by the authors.
\end{acknowledgements}

{\sloppy
\paragraph{Code Availability Statement}
The core \texttt{PRAXIS} code used to produce the results of our study can be obtained from \url{https://github.com/ML4HEP-Theory/PRAXIS}, with the calculations we have shown corresponding to release \texttt{v1.0}. \texttt{PRAXIS} depends upon \MG and \smeft,
both of which are publicly available from their respective developers.
\par}

\onecolumn
\appendix
\section{Collider Process and $\mathcal{O}(\Lambda^{-2})$ SMEFT Operator Mappings}
\label{sec:appA}

\begin{center}
\begin{longtable}{|c|c|c|}
\hline
  Collider Process & \thead{ $\mathcal{O}(\Lambda^{-2})$ Dim-6 SMEFT Operators \\ (non-zero Yukawas and fermion masses)} & \thead{ $\mathcal{O}(\Lambda^{-2})$ Dim-6 SMEFT Operators \\ (light-fermion masses and Yukawas set to zero)} \\ \hline
  $p\, p \rightarrow \mu^{+} \mu^{-}$ &
  \thead{$C_{\varphi \Box}, C_{\varphi D}, C_{\varphi G}, C_{\varphi WB}, C_{e\varphi}, C_{u\varphi}$ \\ 
         $C_{d\varphi}, C_{eW}, C_{eB}, C_{uW}, C_{uB}, C_{dW}, C_{dB}$ \\ 
         $C_{\varphi \ell}^{(1)}, C_{\varphi \ell}^{(3)}, C_{\varphi e}, C_{\varphi q}^{(1)}, C_{\varphi q}^{(3)}, C_{\varphi u}, C_{\varphi d}$ \\ 
         $C_{\ell \ell}^{(1)}, C_{\ell q}^{(1)}, C_{\ell q}^{(3)}, C_{eu}, C_{ed}, C_{\ell u}, C_{\ell d}$ \\ 
         $C_{qe}, C_{\ell e q d}, C_{\ell e q u}^{(1)}, C_{\ell e q u}^{(3)}$} & \thead{$C_{\varphi D}, C_{\varphi W B}, C_{\varphi \ell}^{(1)}, C_{\varphi \ell}^{(3)}, C_{\varphi e}, C_{\varphi q}^{(1)}$ \\ $C_{\varphi q}^{(3)}, C_{\varphi u}, C_{\varphi d}, C_{\ell \ell}^{(1)}, C_{\ell q}^{(1)}, C_{\ell q}^{(3)}$ \\ $C_{eu}, C_{ed}, C_{\ell u}, C_{\ell d}, C_{qe}$} \\ \hline
  $p\,p \rightarrow \mu^{+} \nu_{\mu}$ &
  \thead{$C_{eW}, C_{uW}, C_{dW}, C_{\varphi \ell}^{(3)}, C_{\varphi q}^{(3)}, C_{\varphi u d}$ \\ 
         $C_{\ell \ell}^{(1)}, C_{\ell q}^{(3)}, C_{\ell e q d}, C_{\ell e q u}^{(1)}, C_{\ell e q u}^{(3)}$} & $C_{\varphi \ell}^{(3)}, C_{\varphi q}^{(3)}, C_{\ell \ell}^{(1)}, C_{\ell q}^{(3)}$\\ \hline
  $p \, p \rightarrow Z j$ &
  \thead{$C_{\varphi D}, C_{\varphi W B}, C_{uG}, C_{uW}, C_{uB}, C_{dG}$ \\ 
         $C_{dW}, C_{dB}, C_{\varphi \ell}^{(3)}, C_{\varphi q}^{(1)}, C_{\varphi q}^{(3)}, C_{\varphi u}$ \\ 
         $C_{\varphi d}, C_{\ell \ell}^{(1)}$} & \thead{$C_{\varphi D}, C_{\varphi WB}, C_{\varphi \ell}^{(3)}, C_{\varphi q}^{(1)}, C_{\varphi q}^{(3)}$\\ $C_{\ell \ell}^{(1)}, C_{\varphi u}, C_{\varphi d}$} \\ \hline
  $p\,p \rightarrow W^{-} j$ &
  \thead{$C_{uG}, C_{uW}, C_{dG}, C_{dW}, C_{\varphi \ell}^{(3)}, C_{\varphi  q}^{(3)}$ \\ 
         $C_{\varphi u d}, C_{\ell \ell}^{(1)}$} & $C_{\varphi \ell}^{(3)}, C_{\varphi q}^{(3)}, C_{\ell \ell}^{(1)}$ \\ \hline
  $p\, p \rightarrow t\, \bar{t}$ &
  \thead{$C_{G}, C_{\varphi \Box}, C_{\varphi D}, C_{\varphi G}, C_{\varphi WB}, C_{u\varphi}, C_{d \varphi}$ \\ 
         $C_{uG}, C_{uW}, C_{uB}, C_{dG}, C_{dW}, C_{dB}, C_{\varphi \ell}^{(3)}$ \\ 
         $C_{\varphi q}^{(1)}, C_{\varphi q}^{(3)}, C_{\varphi u}, C_{\varphi d}, C_{\varphi ud}, C_{\ell \ell}^{(1)}, C_{qq}^{(1)}$ \\ 
         $C_{qq}^{(11)}, C_{qq}^{(3)}, C_{qq}^{(31)}, C_{uu}, C_{uu}^{(1)}, C_{ud}^{(1)}, C_{ud}^{(8)}$ \\ 
         $C_{qu}^{(1)}, C_{qu}^{(8)}, C_{qd}^{(1)}, C_{qd}^{(8)}, C_{quqd}^{(1)}, C_{quqd}^{(11)}$ \\ 
         $C_{quqd}^{(8)}, C_{quqd}^{(81)}$} & \thead{$C_{G}, C_{\varphi \Box}, C_{\varphi D}, C_{\varphi G}, C_{\varphi WB}, C_{u\varphi}$ \\ $C_{uG}, C_{uW}, C_{uB}, C_{\varphi \ell}^{(3)}, C_{\varphi q}^{(1)}, C_{\varphi q}^{(3)}$ \\ $C_{\varphi u}, C_{\varphi d}, C_{\ell \ell}^{(1)}, C_{qq}^{(1)}, C_{qq}^{(11)}, C_{qq}^{(3)}$ \\ $C_{qq}^{(31)}, C_{uu}, C_{uu}^{(1)}, C_{ud}^{(1)}, C_{ud}^{(8)}, C_{qu}^{(1)}$ \\ $C_{qu}^{(8)}, C_{qd}^{(1)}, C_{qd}^{(8)}$} \\ \hline
  $p\, p \rightarrow W^{+}\, W^{-}$ &
  \thead{$C_{W}, C_{\varphi \Box}, C_{\varphi D}, C_{\varphi G}, C_{\varphi W}, C_{\varphi WB}$\\
  $C_{ u \varphi}, C_{d \varphi}, C_{u W}, C_{uB}, C_{dW}, C_{dB}$\\
  $C_{\varphi \ell}^{(3)}, C_{\varphi q}^{(1)}, C_{\varphi q}^{(3)}, C_{\varphi u}, C_{\varphi d}, C_{\varphi u d}, C_{\ell \ell}^{(1)}$
  } & \thead{$C_{W}, C_{\varphi \Box}, C_{\varphi D}, C_{\varphi G}, C_{\varphi W}, C_{\varphi WB}$ \\ $C_{\varphi \ell}^{(3)}, C_{\varphi q}^{(1)}, C_{\varphi q}^{(3)}, C_{\varphi u}, C_{\varphi d}, C_{\ell \ell}^{(1)}$}\\
  \hline
  $p\, p \rightarrow Z\, Z\, Z$ &
  \thead{$C_{\varphi \Box}, C_{\varphi D}, C_{\varphi W}, C_{\varphi B}, C_{\varphi WB}$\\
  $C_{u\varphi}, C_{d\varphi}, C_{uW}, C_{uB}, C_{dW}, C_{dB}$\\
  $C_{\varphi \ell}^{(3)}, C_{\varphi q}^{(1)}, C_{\varphi q}^{(3)}, C_{\varphi u}, C_{\varphi d}, C_{\ell \ell}^{(1)}$
  } & \thead{$C_{\varphi \Box}, C_{\varphi D}, C_{\varphi W}, C_{\varphi B}, C_{\varphi WB}$ \\ $C_{\varphi \ell}^{(3)}, C_{\varphi q}^{(1)}, C_{\varphi q}^{(3)}, C_{\varphi u}, C_{\varphi d}, C_{\ell \ell}^{(1)}$} \\
  \hline
  $p\, p \rightarrow Z\, h$ &
  \thead{$C_{\varphi \Box}, C_{\varphi D}, C_{\varphi W}, C_{\varphi B}, C_{\varphi WB}$\\
  $C_{u\varphi}, C_{d\varphi}, C_{uW}, C_{uB}, C_{dW}, C_{dB}$\\
  $C_{\varphi \ell}^{(3)}, C_{\varphi q}^{(1)}, C_{\varphi q}^{(3)}, C_{\varphi u}, C_{\varphi d}, C_{\ell \ell}^{(1)}$
  } & \thead{$C_{\varphi \Box}, C_{\varphi D}, C_{\varphi W}, C_{\varphi B}, C_{\varphi WB}$ \\ $C_{\varphi \ell}^{(3)}, C_{\varphi q}^{(1)}, C_{\varphi q}^{(3)}, C_{\varphi u}, C_{\varphi d}, C_{\ell \ell}^{(1)}$} \\
  \hline
  $p\, p \rightarrow W^{+}\, h$ &
  \thead{$C_{\varphi \Box}, C_{\varphi D}, C_{\varphi W}, C_{u \varphi}, C_{d \varphi}, C_{uW}, C_{dW}$\\
  $C_{\varphi \ell}^{(3)}, C_{\varphi q}^{(3)}, C_{\varphi u d}, C_{\ell \ell}^{(1)}$
  } & $C_{\varphi \Box}, C_{\varphi D}, C_{\varphi W}, C_{\varphi \ell}^{(3)}, C_{\varphi q}^{(3)}, C_{\ell \ell}^{(1)}$\\
  \hline
  $p\, p \rightarrow h\, h$ &
  \thead{$C_{\varphi}, C_{\varphi \Box}, C_{\varphi D}, C_{\varphi G}, C_{u\varphi}, C_{d\varphi}, C_{\varphi \ell}^{(3)}, C_{\ell \ell}^{(1)}$
  } & $C_{\varphi}, C_{\varphi \Box}, C_{\varphi D}, C_{\varphi G}, C_{\varphi \ell}^{(3)}, C_{\ell \ell}^{(1)}$\\
  \hline
  $p\, p \rightarrow W^{+}\, Z$ & \thead{$C_{W}, C_{\varphi D}, C_{\varphi WB}, C_{uW}, C_{uB}, C_{dW}, C_{dB}$ \\ $C_{\varphi \ell}^{(3)}, C_{\varphi q}^{(1)}, C_{\varphi q}^{(3)}, C_{\varphi u}, C_{\varphi d}, C_{\varphi ud}, C_{\ell \ell}^{(1)}$}& \thead{$C_{W}, C_{\varphi D}, C_{\varphi WB}, C_{\varphi \ell}^{(3)}, C_{\varphi q}^{(1)}$ \\ $C_{\varphi q}^{(3)}, C_{\ell \ell}^{(1)}$}\\
  \hline
  $p\, p \rightarrow Z\, \gamma$ & \thead{$C_{\varphi \Box}, C_{\varphi D}, C_{\varphi G}, C_{\varphi W}, C_{\varphi B}, C_{\varphi WB}$ \\ $C_{u\varphi}, C_{d\varphi}, C_{uW}, C_{uB}, C_{dW}, C_{dB}$ \\ $C_{\varphi \ell}^{(3)}, C_{\varphi q}^{(1)}, C_{\varphi q}^{(3)}, C_{\varphi u}, C_{\varphi d}, C_{\ell \ell}^{(1)}$} & \thead{$C_{\varphi D}, C_{\varphi G}, C_{\varphi W}, C_{\varphi B}, C_{\varphi WB}$ \\ $C_{\varphi \ell}^{(3)}, C_{\varphi q}^{(1)}, C_{\varphi q}^{(3)}, C_{\varphi u}, C_{\varphi d}, C_{\ell \ell}^{(1)}$}\\
  \hline
\end{longtable}
\end{center}

%
%
\twocolumn
\bibliographystyle{utphys}
\bibliography{references}

@article{DasBakshi:2025dcg,
    author = "Das Bakshi, Supratim and Hobbs, T. J. and Kriesten, Brandon",
    title = "{Reusable theory representations for colliders: a demonstrator SMEFT foundation model}",
    eprint = "2512.15862",
    archivePrefix = "arXiv",
    primaryClass = "hep-ph",
    reportNumber = "ANL-201447",
    month = "12",
    year = "2025"
}

@article{Fox:2026dqc,
    author = "Fox, Judy and Fox, Geoffrey",
    title = "{Experiments in Agentic AI for Science}",
    eprint = "2605.26305",
    archivePrefix = "arXiv",
    primaryClass = "cs.AI",
    month = "5",
    year = "2026"
}

@article{Desai:2026nmx,
    author = "Desai, Aman",
    title = "{RooAgent: An LLM Agent for Root-Based High Energy Physics Analysis}",
    eprint = "2605.17318",
    archivePrefix = "arXiv",
    primaryClass = "hep-ph",
    month = "5",
    year = "2026"
}

@article{Cakir:2026jev,
    author = "Cakir, Altan and Yerlikaya, Ayca",
    title = "{From Experimental Limits to Physical Insight: A Retrieval-Augmented Multi-Agent Framework for Interpreting Searches Beyond the Standard Model}",
    eprint = "2605.02491",
    archivePrefix = "arXiv",
    primaryClass = "hep-ex",
    month = "5",
    year = "2026"
}

@article{He:2026jjb,
    author = "He, Mingfeng and others",
    title = "{Dr.Sai: An agentic AI for real-world physics analysis at BESIII}",
    eprint = "2604.22541",
    archivePrefix = "arXiv",
    primaryClass = "hep-ex",
    month = "4",
    year = "2026"
}

@article{Chung:2026elz,
    author = "Chung, Wonyong and Liu, Qibin and Wu, Liangyu and Gonski, Julia",
    title = "{Agentic-AI Detector Co-design and Optimization in Vertically-Integrated Differentiable Full Simulations}",
    eprint = "2604.21804",
    archivePrefix = "arXiv",
    primaryClass = "physics.ins-det",
    month = "4",
    year = "2026"
}

@article{Menzo:2026qrl,
    author = "Menzo, Tony and Roman, Alexander and Fleming, George T. and Gleyzer, Sergei and Matchev, Konstantin T. and Mrenna, Stephen",
    title = "{Agentic Diagrammatica: Towards Autonomous Symbolic Computation in High Energy Physics}",
    eprint = "2603.26990",
    archivePrefix = "arXiv",
    primaryClass = "hep-ph",
    reportNumber = "FERMILAB-PUB-26-0208-T",
    month = "3",
    year = "2026"
}

@article{Tan:2026ier,
    author = "Tan, Jin-Xin and Miao, Ting-Jia and Zhang, Mu-Hua and Pang, Xiang-He and Liu, Ze-Xi and Zhang, Lin-Feng and Chen, Si-Heng and Wang, Wei",
    title = "{Automated Extraction of Collins-Soper Kernel from Lattice QCD using An Autonomous AI Physicist System}",
    eprint = "2603.22471",
    archivePrefix = "arXiv",
    primaryClass = "hep-lat",
    month = "3",
    year = "2026"
}

@article{Moreno:2026mqk,
    author = "Moreno, Eric A. and Bright-Thonney, Samuel and Novak, Andrzej and Garcia, Dolores and Harris, Philip",
    title = "{AI Agents Can Already Autonomously Perform Experimental High Energy Physics}",
    eprint = "2603.20179",
    archivePrefix = "arXiv",
    primaryClass = "hep-ex",
    month = "3",
    year = "2026"
}

@article{Badea:2026klb,
    author = "Badea, Anthony and Chen, Yi and Maggi, Marcello and Lee, Yen-Jie",
    collaboration = "Electron-Positron Alliance",
    title = "{Agentic AI -- Physicist Collaboration in Experimental Particle Physics: A Proof-of-Concept Measurement with LEP Open Data}",
    eprint = "2603.05735",
    archivePrefix = "arXiv",
    primaryClass = "hep-ex",
    month = "3",
    year = "2026"
}

@article{Atif:2026eju,
    author = "Atif, Mohammad and others",
    title = "{CelloAI Benchmarks: Toward Repeatable Evaluation of AI Assistants}",
    eprint = "2603.01051",
    archivePrefix = "arXiv",
    primaryClass = "hep-ex",
    month = "3",
    year = "2026"
}

@inproceedings{Hill:2026naa,
    author = "Hill, Justin and Ryoo, Hong Joo",
    title = "{GRACE: an Agentic AI for Particle Physics Experiment Design and Simulation}",
    eprint = "2602.15039",
    archivePrefix = "arXiv",
    primaryClass = "hep-ex",
    month = "1",
    year = "2026"
}

@article{Menzo:2025cim,
    author = {Menzo, Tony and Roman, Alexander and Gleyzer, Sergei and Matchev, Konstantin and Fleming, George T. and H{\"o}che, Stefan and Mrenna, Stephen and Shyamsundar, Prasanth},
    title = "{HEPTAPOD: Orchestrating High Energy Physics Workflows Towards Autonomous Agency}",
    eprint = "2512.15867",
    archivePrefix = "arXiv",
    primaryClass = "hep-ph",
    reportNumber = "FERMILAB-PUB-25-0923-CSAID-ETD-T",
    month = "12",
    year = "2025"
}

@inproceedings{Gendreau-Distler:2025fsj,
    author = "Gendreau-Distler, Eli and Ho, Joshua and Kim, Dongwon and Le Pottier, Luc Tomas and Wang, Haichen and Yang, Chengxi",
    title = "{Automating High Energy Physics Data Analysis with LLM-Powered Agents}",
    booktitle = "{39th Annual Conference on Neural Information Processing Systems}: {Includes Machine Learning and the Physical Sciences (ML4PS)}",
    eprint = "2512.07785",
    archivePrefix = "arXiv",
    primaryClass = "physics.data-an",
    month = "12",
    year = "2025"
}

@article{Song:2025odk,
    author = "Song, Zhuo-Yang and others",
    title = "{Iterated Agent for Symbolic Regression}",
    eprint = "2510.08317",
    archivePrefix = "arXiv",
    primaryClass = "physics.comp-ph",
    month = "10",
    year = "2025"
}

@article{Bakshi:2025fgx,
    author = "Bakshi, S. D. and others",
    title = "{ArgoLOOM: agentic AI for fundamental physics from quarks to cosmos}",
    eprint = "2510.02426",
    archivePrefix = "arXiv",
    primaryClass = "hep-ph",
    reportNumber = "ANL-199516",
    month = "10",
    year = "2025"
}

@article{Diefenbacher:2025zzn,
    author = {Diefenbacher, Sascha and Hallin, Anna and Kasieczka, Gregor and Kr{\"a}mer, Michael and Lauscher, Anne and Lukas, Tim},
    title = "{Agents of Discovery}",
    eprint = "2509.08535",
    archivePrefix = "arXiv",
    primaryClass = "hep-ph",
    month = "9",
    year = "2025"
}

@article{Miao:2025sms,
    author = "Miao, Tingjia and others",
    title = "{PhysMaster: Building an Autonomous AI Physicist for Theoretical and Computational Physics Research}",
    eprint = "2512.19799",
    archivePrefix = "arXiv",
    primaryClass = "cs.AI",
    month = "12",
    year = "2025"
}

@article{Plehn:2026gxv,
    author = "Plehn, Tilman and Schiller, Daniel and Schmal, Nikita",
    title = "{MadAgents}",
    eprint = "2601.21015",
    archivePrefix = "arXiv",
    primaryClass = "hep-ph",
    month = "1",
    year = "2026"
}

@article{Qiu:2026iby,
    author = "Qiu, Shi and Cai, Zeyu and Wei, Jiashen and Li, Zeyu and Yin, Yixuan and Cao, Qing-Hong and Liu, Chang and Luo, Ming-xing and Yuan, Xing-Bo and Zhu, Hua Xing",
    title = "{An End-to-end Architecture for Collider Physics and Beyond}",
    eprint = "2603.14553",
    archivePrefix = "arXiv",
    primaryClass = "hep-ph",
    reportNumber = "CPTNP-2026-012",
    month = "3",
    year = "2026"
}

@article{Agrawal:2026lvg,
    author = "Agrawal, Prateek and Craig, Nathaniel and Madden, Amalia and Lombera, I{\~n}igo Valenzuela",
    title = "{The FERMIACC: Agents for Particle Theory}",
    eprint = "2603.22538",
    archivePrefix = "arXiv",
    primaryClass = "hep-ph",
    month = "3",
    year = "2026"
}

@article{Wang:2026jjn,
    author = "Wang, Isaac R.",
    title = "{LeWRON: Agentic Analysis of Electroweak Phase Transitions}",
    eprint = "2606.19425",
    archivePrefix = "arXiv",
    primaryClass = "hep-ph",
    reportNumber = "FERMILAB-PUB-26-0408-T",
    month = "6",
    year = "2026"
}

@article{Guo:2026ifi,
    author = "Guo, Yu-Chen and Wang, Jie and Yang, Ji-Chong",
    title = "{SMEFT-Pheno-Agent: a natural-language-driven AI agent for machine-learning-assisted Standard Model Effective Field Theory phenomenology}",
    eprint = "2607.22331",
    archivePrefix = "arXiv",
    primaryClass = "hep-ph",
    month = "7",
    year = "2026"
}

@article{Birk:2026zpd,
    author = "Birk, Joschka and Kasieczka, Gregor and Mishra-Sharma, Siddharth and Nachman, Benjamin and Noll, Dennis and Wamorkar, Tanvi",
    title = "{A Scientific Human-Agent Reproduction Pipeline}",
    eprint = "2604.18752",
    archivePrefix = "arXiv",
    primaryClass = "hep-ph",
    doi = "10.5281/zenodo.21078068",
    month = "4",
    year = "2026"
}

@article{Niarchos:2026fbt,
    author = "Niarchos, Vasilis and Papageorgakis, Constantinos and Stapleton, Alexander G. and Trifinopoulos, Sokratis",
    title = "{When Does Critique Improve AI-Assisted Theoretical Physics? SCALAR: Structured Critic--Actor Loop for Agentic Reasoning}",
    eprint = "2605.06772",
    archivePrefix = "arXiv",
    primaryClass = "cs.AI",
    reportNumber = "CCTP-2026-7, ITCP-2026-7, CERN-TH-2026-097, QMUL-PH-26-15",
    month = "5",
    year = "2026"
}

@article{Faroughy:2026dkj,
    author = "Faroughy, Darius A. and Palacios Schweitzer, Sofia and Pang, Ian and Mishra-Sharma, Siddharth and Shih, David",
    title = "{Collider-Bench: Benchmarking AI Agents with Particle Physics Analysis Reproduction}",
    eprint = "2605.13950",
    archivePrefix = "arXiv",
    primaryClass = "cs.LG",
    month = "5",
    year = "2026"
}

@article{Cheng:2026zvl,
    author = "Cheng, Chi Lung and Corrodi, Simon and Hobbs, T. J. and Mete, Alaettin Serhan and Nachman, Benjamin",
    title = "{An AI-ready, polarized electron-positron collision dataset}",
    eprint = "2606.00224",
    archivePrefix = "arXiv",
    primaryClass = "hep-ex",
    doi = "10.1088/2632-2153/aea5d7",
    journal = "Mach. Learn. Sci. Tech.",
    volume = "7",
    number = "5",
    pages = "050602",
    year = "2026"
}

@article{smeftreview,
    author = "Brivio, Ilaria and Trott, Michael",
    title = "{The Standard Model as an Effective Field Theory}",
    eprint = "1706.08945",
    archivePrefix = "arXiv",
    primaryClass = "hep-ph",
    doi = "10.1016/j.physrep.2018.11.002",
    journal = "Phys. Rept.",
    volume = "793",
    pages = "1--98",
    year = "2019"
}

@article{warsaw,
    author = "Grzadkowski, B. and Iskrzynski, M. and Misiak, M. and Rosiek, J.",
    title = "{Dimension-Six Terms in the Standard Model Lagrangian}",
    eprint = "1008.4884",
    archivePrefix = "arXiv",
    primaryClass = "hep-ph",
    doi = "10.1007/JHEP10(2010)085",
    journal = "JHEP",
    volume = "10",
    pages = "085",
    year = "2010"
}

@article{fitmaker,
    author = "Ellis, John and Madigan, Maeve and Mimasu, Ken and Sanz, Veronica and You, Tevong",
    title = "{Top, Higgs, Diboson and Electroweak Fit to the Standard Model Effective Field Theory}",
    eprint = "2012.02779",
    archivePrefix = "arXiv",
    primaryClass = "hep-ph",
    doi = "10.1007/JHEP04(2021)279",
    journal = "JHEP",
    volume = "04",
    pages = "279",
    year = "2021"
}

@article{smefit,
    author = "Ethier, Jacob J. and Magni, Giacomo and Maltoni, Fabio and Mantani, Luca and Nocera, Emanuele R. and Rojo, Juan and Slade, Emma and Vryonidou, Eleni and Zhang, Cen",
    title = "{Combined SMEFT interpretation of Higgs, diboson, and top quark data from the LHC}",
    eprint = "2105.00006",
    archivePrefix = "arXiv",
    primaryClass = "hep-ph",
    doi = "10.1007/JHEP11(2021)089",
    journal = "JHEP",
    volume = "11",
    pages = "089",
    year = "2021"
}

@article{mg5,
    author = "Alwall, J. and Frederix, R. and Frixione, S. and Hirschi, V. and Maltoni, F. and Mattelaer, O. and Shao, H. -S. and Stelzer, T. and Torrielli, P. and Zaro, M.",
    title = "{The automated computation of tree-level and next-to-leading order differential cross sections, and their matching to parton shower simulations}",
    eprint = "1405.0301",
    archivePrefix = "arXiv",
    primaryClass = "hep-ph",
    doi = "10.1007/JHEP07(2014)079",
    journal = "JHEP",
    volume = "07",
    pages = "079",
    year = "2014"
}

@article{ufo,
    author = "Degrande, Celine and Duhr, Claude and Fuks, Benjamin and Grellscheid, David and Mattelaer, Olivier and Reiter, Thomas",
    title = "{UFO - The Universal FeynRules Output}",
    eprint = "1108.2040",
    archivePrefix = "arXiv",
    primaryClass = "hep-ph",
    doi = "10.1016/j.cpc.2012.01.022",
    journal = "Comput. Phys. Commun.",
    volume = "183",
    pages = "1201--1214",
    year = "2012"
}

@article{smeftsim1,
    author = "Brivio, Ilaria and Jiang, Yun and Trott, Michael",
    title = "{The SMEFTsim package, theory and tools}",
    eprint = "1709.06492",
    archivePrefix = "arXiv",
    primaryClass = "hep-ph",
    doi = "10.1007/JHEP12(2017)070",
    journal = "JHEP",
    volume = "12",
    pages = "070",
    year = "2017"
}

@article{smeftsim3,
    author = "Brivio, Ilaria",
    title = "{SMEFTsim 3.0 --- a practical guide}",
    eprint = "2012.11343",
    archivePrefix = "arXiv",
    primaryClass = "hep-ph",
    doi = "10.1007/JHEP04(2021)073",
    journal = "JHEP",
    volume = "04",
    pages = "073",
    year = "2021"
}

@article{rge3,
    author = "Alonso, Rodrigo and Jenkins, Elizabeth E. and Manohar, Aneesh V. and Trott, Michael",
    title = "{Renormalization Group Evolution of the Standard Model Dimension Six Operators III: Gauge Coupling Dependence and Phenomenology}",
    eprint = "1312.2014",
    archivePrefix = "arXiv",
    primaryClass = "hep-ph",
    doi = "10.1007/JHEP04(2014)159",
    journal = "JHEP",
    volume = "04",
    pages = "159",
    year = "2014"
}

@article{noninterference,
    author = "Azatov, Aleksandr and Contino, Roberto and Machado, Camila S. and Riva, Francesco",
    title = "{Helicity selection rules and noninterference for BSM amplitudes}",
    eprint = "1607.05236",
    archivePrefix = "arXiv",
    primaryClass = "hep-ph",
    doi = "10.1103/PhysRevD.95.065014",
    journal = "Phys. Rev. D",
    volume = "95",
    number = "6",
    pages = "065014",
    year = "2017"
}

@article{smelli,
    author = "Aebischer, Jason and Kumar, Jacky and Stangl, Peter and Straub, David M.",
    title = "{A Global Likelihood for Precision Constraints and Flavour Anomalies}",
    eprint = "1810.07698",
    archivePrefix = "arXiv",
    primaryClass = "hep-ph",
    doi = "10.1140/epjc/s10052-019-6977-z",
    journal = "Eur. Phys. J. C",
    volume = "79",
    number = "6",
    pages = "509",
    year = "2019"
}

@article{flavio,
    author = "Straub, David M.",
    title = "{flavio: a Python package for flavour and precision phenomenology in the Standard Model and beyond}",
    eprint = "1810.08132",
    archivePrefix = "arXiv",
    primaryClass = "hep-ph",
    month = "10",
    year = "2018"
}

@article{wilson,
    author = "Aebischer, Jason and Kumar, Jacky and Straub, David M.",
    title = "{Wilson: a Python package for the running and matching of Wilson coefficients above and below the electroweak scale}",
    eprint = "1804.05033",
    archivePrefix = "arXiv",
    primaryClass = "hep-ph",
    doi = "10.1140/epjc/s10052-018-6492-7",
    journal = "Eur. Phys. J. C",
    volume = "78",
    number = "12",
    pages = "1026",
    year = "2018"
}

@article{ALEPH:2005ab,
    author = "Schael, S. and others",
    collaboration = "ALEPH, DELPHI, L3, OPAL, SLD, LEP Electroweak Working Group, SLD Electroweak Group, SLD Heavy Flavour Group",
    title = "{Precision electroweak measurements on the $Z$ resonance}",
    eprint = "hep-ex/0509008",
    archivePrefix = "arXiv",
    reportNumber = "SLAC-R-774",
    doi = "10.1016/j.physrep.2005.12.006",
    journal = "Phys. Rept.",
    volume = "427",
    pages = "257--454",
    year = "2006"
}

@article{ALEPH:2013dgf,
    author = "Schael, S. and others",
    collaboration = "ALEPH, DELPHI, L3, OPAL, LEP Electroweak",
    title = "{Electroweak Measurements in Electron-Positron Collisions at W-Boson-Pair Energies at LEP}",
    eprint = "1302.3415",
    archivePrefix = "arXiv",
    primaryClass = "hep-ex",
    reportNumber = "CERN-PH-EP-2013-022",
    doi = "10.1016/j.physrep.2013.07.004",
    journal = "Phys. Rept.",
    volume = "532",
    pages = "119--244",
    year = "2013"
}

@article{pdfsmeft1,
    author = "Greljo, Admir and Iranipour, Shayan and Kassabov, Zahari and Madigan, Maeve and Moore, James and Rojo, Juan and Ubiali, Maria and Voisey, Cameron",
    title = "{Parton distributions in the SMEFT from high-energy Drell-Yan tails}",
    eprint = "2104.02723",
    archivePrefix = "arXiv",
    primaryClass = "hep-ph",
    doi = "10.1007/JHEP07(2021)122",
    journal = "JHEP",
    volume = "07",
    pages = "122",
    year = "2021"
}

@article{pdfsmeft2,
    author = "Gao, Jun and Gao, MeiSen and Hobbs, T. J. and Liu, DianYu and Shen, XiaoMin",
    title = "{Simultaneous CTEQ-TEA extraction of PDFs and SMEFT parameters from jet and $t{\bar t}$ data}",
    eprint = "2211.01094",
    archivePrefix = "arXiv",
    primaryClass = "hep-ph",
    doi = "10.1007/JHEP05(2023)003",
    journal = "JHEP",
    volume = "05",
    pages = "003",
    year = "2023"
}

@article{dim8a,
    author = "Murphy, Christopher W.",
    title = "{Dimension-8 operators in the Standard Model Effective Field Theory}",
    eprint = "2005.00059",
    archivePrefix = "arXiv",
    primaryClass = "hep-ph",
    doi = "10.1007/JHEP10(2020)174",
    journal = "JHEP",
    volume = "10",
    pages = "174",
    year = "2020"
}

@article{dim8b,
    author = "Li, Hao-Lin and Ren, Zhe and Shu, Jing and Xiao, Ming-Lei and Yu, Jiang-Hao and Zheng, Yu-Hui",
    title = "{Complete set of dimension-eight operators in the standard model effective field theory}",
    eprint = "2005.00008",
    archivePrefix = "arXiv",
    primaryClass = "hep-ph",
    doi = "10.1103/PhysRevD.104.015026",
    journal = "Phys. Rev. D",
    volume = "104",
    pages = "015026",
    year = "2021"
}

@article{Ball:2012cx,
  author        = "Ball, Richard D. and others",
  title         = "{Parton distributions with LHC data}",
  eprint        = "1207.1303",
  archivePrefix = "arXiv",
  primaryClass  = "hep-ph",
  doi           = "10.1016/j.nuclphysb.2012.10.003",
  journal       = "Nucl. Phys. B",
  volume        = "867",
  pages         = "244",
  year          = "2013"
}

@article{DasBakshi:2026tkq,
    author = "Das Bakshi, Supratim and Hobbs, T. J. and Kriesten, Brandon",
    title = "{Nuclear deep-inelastic scattering as a BSM probe via SMEFT}",
    eprint = "2611.31401",
    archivePrefix = "arXiv",
    primaryClass = "hep-ph",
    month = "11",
    year = "2026"
}

\end{document}